\documentclass[longauth]{aa}

\usepackage{graphicx}
\usepackage{natbib}
\usepackage{stfloats}
\usepackage{siunitx}

\usepackage{txfonts}
\usepackage[pdfencoding=auto,psdextra,hyperfootnotes=false]{hyperref}
\hypersetup{
  colorlinks=true,
  linkcolor=blue,
  filecolor=magenta,   
  urlcolor=blue,
  citecolor=blue
}
\makeatletter
\renewcommand*\aa@pageof{, page \thepage{} of \pageref*{LastPage}}
\makeatother

\usepackage[utf8]{inputenc}

\renewcommand{\linenumbers}[0]{}

\usepackage{euclid}

\begin{document}

\title{\Euclid\/: \texttt{Anomalus}, a deep learning framework for anomaly detection in \Euclid's spectroscopic and photometric data\thanks{This paper is published on behalf of the Euclid Consortium}}

\newcommand{\orcid}[1]{} 
\author{P.~A.~C.~Cunha\orcid{0000-0002-9454-859X}\thanks{\email{pedro.coelhocunha@unibo.it}}\inst{\ref{aff1},\ref{aff2}}
\and M.~Bolzonella\orcid{0000-0003-3278-4607}\inst{\ref{aff2}}
\and G.~Stevens\orcid{0000-0002-8885-4443}\inst{\ref{aff3}}
\and A.~Enia\orcid{0000-0002-0200-2857}\inst{\ref{aff4},\ref{aff2}}
\and A.~Humphrey\orcid{0000-0002-0510-2351}\inst{\ref{aff5}}
\and X.~Lopez~Lopez\orcid{0009-0008-5194-5908}\inst{\ref{aff2}}
\and M.~Talia\orcid{0000-0003-4352-2063}\inst{\ref{aff6},\ref{aff2}}
\and M.~Scialpi\orcid{0009-0006-5100-4986}\inst{\ref{aff7},\ref{aff8},\ref{aff9}}
\and A.~Paulino-Afonso\orcid{0000-0002-0943-0694}\inst{\ref{aff10},\ref{aff5}}
\and S.~Quai\orcid{0000-0002-0449-8163}\inst{\ref{aff6},\ref{aff2}}
\and L.~Pozzetti\orcid{0000-0001-7085-0412}\inst{\ref{aff2}}
\and M.~Siudek\orcid{0000-0002-2949-2155}\inst{\ref{aff11},\ref{aff12},\ref{aff13}}
\and L.~Bisigello\orcid{0000-0003-0492-4924}\inst{\ref{aff14}}
\and I.~Saccheo\inst{\ref{aff3}}
\and S.~Serjeant\orcid{0000-0002-0517-7943}\inst{\ref{aff15}}
\and F.~Rigamonti\orcid{0000-0001-7880-8825}\inst{\ref{aff16}}
\and D.~Vergani\orcid{0000-0003-0898-2216}\inst{\ref{aff2}}
\and Y.~Copin\orcid{0000-0002-5317-7518}\inst{\ref{aff17}}
\and V.~Allevato\orcid{0000-0001-7232-5152}\inst{\ref{aff18}}
\and N.~Aghanim\orcid{0000-0002-6688-8992}\inst{\ref{aff19}}
\and S.~Andreon\orcid{0000-0002-2041-8784}\inst{\ref{aff20}}
\and N.~Auricchio\orcid{0000-0003-4444-8651}\inst{\ref{aff2}}
\and C.~Baccigalupi\orcid{0000-0002-8211-1630}\inst{\ref{aff21},\ref{aff22},\ref{aff23},\ref{aff24}}
\and M.~Baldi\orcid{0000-0003-4145-1943}\inst{\ref{aff1},\ref{aff2},\ref{aff25}}
\and A.~Balestra\orcid{0000-0002-6967-261X}\inst{\ref{aff14}}
\and S.~Bardelli\orcid{0000-0002-8900-0298}\inst{\ref{aff2}}
\and P.~Battaglia\orcid{0000-0002-7337-5909}\inst{\ref{aff2}}
\and A.~Biviano\orcid{0000-0002-0857-0732}\inst{\ref{aff22},\ref{aff21}}
\and E.~Branchini\orcid{0000-0002-0808-6908}\inst{\ref{aff26},\ref{aff27},\ref{aff20}}
\and M.~Brescia\orcid{0000-0001-9506-5680}\inst{\ref{aff28},\ref{aff18}}
\and S.~Camera\orcid{0000-0003-3399-3574}\inst{\ref{aff29},\ref{aff30},\ref{aff31}}
\and V.~Capobianco\orcid{0000-0002-3309-7692}\inst{\ref{aff31}}
\and C.~Carbone\orcid{0000-0003-0125-3563}\inst{\ref{aff32}}
\and J.~Carretero\orcid{0000-0002-3130-0204}\inst{\ref{aff33},\ref{aff34}}
\and M.~Castellano\orcid{0000-0001-9875-8263}\inst{\ref{aff35}}
\and G.~Castignani\orcid{0000-0001-6831-0687}\inst{\ref{aff2}}
\and S.~Cavuoti\orcid{0000-0002-3787-4196}\inst{\ref{aff18},\ref{aff36}}
\and P.-Y.~Chabaud\orcid{0009-0002-7741-4722}\inst{\ref{aff37}}
\and A.~Cimatti\inst{\ref{aff38}}
\and C.~Colodro-Conde\inst{\ref{aff11}}
\and G.~Congedo\orcid{0000-0003-2508-0046}\inst{\ref{aff39}}
\and C.~J.~Conselice\orcid{0000-0003-1949-7638}\inst{\ref{aff40}}
\and L.~Conversi\orcid{0000-0002-6710-8476}\inst{\ref{aff41},\ref{aff42}}
\and F.~Courbin\orcid{0000-0003-0758-6510}\inst{\ref{aff43},\ref{aff44},\ref{aff45}}
\and H.~M.~Courtois\orcid{0000-0003-0509-1776}\inst{\ref{aff46}}
\and M.~Cropper\orcid{0000-0003-4571-9468}\inst{\ref{aff47}}
\and A.~Da~Silva\orcid{0000-0002-6385-1609}\inst{\ref{aff48},\ref{aff49}}
\and H.~Degaudenzi\orcid{0000-0002-5887-6799}\inst{\ref{aff50}}
\and G.~De~Lucia\orcid{0000-0002-6220-9104}\inst{\ref{aff22}}
\and H.~Dole\orcid{0000-0002-9767-3839}\inst{\ref{aff19}}
\and F.~Dubath\orcid{0000-0002-6533-2810}\inst{\ref{aff50}}
\and X.~Dupac\inst{\ref{aff42}}
\and S.~Escoffier\orcid{0000-0002-2847-7498}\inst{\ref{aff51}}
\and M.~Farina\orcid{0000-0002-3089-7846}\inst{\ref{aff52}}
\and R.~Farinelli\inst{\ref{aff2}}
\and F.~Faustini\orcid{0000-0001-6274-5145}\inst{\ref{aff35}}
\and S.~Ferriol\inst{\ref{aff17}}
\and S.~Fotopoulou\orcid{0000-0002-9686-254X}\inst{\ref{aff3}}
\and N.~Fourmanoit\orcid{0009-0005-6816-6925}\inst{\ref{aff51}}
\and M.~Frailis\orcid{0000-0002-7400-2135}\inst{\ref{aff22}}
\and E.~Franceschi\orcid{0000-0002-0585-6591}\inst{\ref{aff2}}
\and M.~Fumana\orcid{0000-0001-6787-5950}\inst{\ref{aff32}}
\and L.~Gabarra\orcid{0000-0002-8486-8856}\inst{\ref{aff53}}
\and S.~Galeotta\orcid{0000-0002-3748-5115}\inst{\ref{aff22}}
\and K.~George\orcid{0000-0002-1734-8455}\inst{\ref{aff54}}
\and B.~Gillis\orcid{0000-0002-4478-1270}\inst{\ref{aff39}}
\and C.~Giocoli\orcid{0000-0002-9590-7961}\inst{\ref{aff2},\ref{aff25}}
\and J.~Gracia-Carpio\orcid{0000-0003-4689-3134}\inst{\ref{aff55}}
\and B.~R.~Granett\orcid{0000-0003-2694-9284}\inst{\ref{aff20}}
\and A.~Grazian\orcid{0000-0002-5688-0663}\inst{\ref{aff14}}
\and F.~Grupp\inst{\ref{aff55},\ref{aff56}}
\and S.~Gwyn\orcid{0000-0001-8221-8406}\inst{\ref{aff57}}
\and W.~G.~Hartley\orcid{0000-0002-4563-5101}\inst{\ref{aff50}}
\and S.~V.~H.~Haugan\orcid{0000-0001-9648-7260}\inst{\ref{aff58}}
\and S.~Hemmati\orcid{0000-0003-2226-5395}\inst{\ref{aff59}}
\and W.~Holmes\orcid{0009-0007-8554-4646}\inst{\ref{aff60}}
\and I.~M.~Hook\orcid{0000-0002-2960-978X}\inst{\ref{aff61}}
\and F.~Hormuth\inst{\ref{aff62}}
\and A.~Hornstrup\orcid{0000-0002-3363-0936}\inst{\ref{aff63},\ref{aff64}}
\and K.~Jahnke\orcid{0000-0003-3804-2137}\inst{\ref{aff65}}
\and M.~Jhabvala\inst{\ref{aff66}}
\and B.~Joachimi\orcid{0000-0001-7494-1303}\inst{\ref{aff67}}
\and S.~Kermiche\orcid{0000-0002-0302-5735}\inst{\ref{aff51}}
\and A.~Kiessling\orcid{0000-0002-2590-1273}\inst{\ref{aff60}}
\and B.~Kubik\orcid{0009-0006-5823-4880}\inst{\ref{aff17}}
\and M.~K\"ummel\orcid{0000-0003-2791-2117}\inst{\ref{aff56}}
\and H.~Kurki-Suonio\orcid{0000-0002-4618-3063}\inst{\ref{aff68},\ref{aff69}}
\and A.~M.~C.~Le~Brun\orcid{0000-0002-0936-4594}\inst{\ref{aff70}}
\and V.~Le~Brun\orcid{0000-0002-5027-1939}\inst{\ref{aff37}}
\and S.~Ligori\orcid{0000-0003-4172-4606}\inst{\ref{aff31}}
\and P.~B.~Lilje\orcid{0000-0003-4324-7794}\inst{\ref{aff58}}
\and V.~Lindholm\orcid{0000-0003-2317-5471}\inst{\ref{aff68},\ref{aff69}}
\and I.~Lloro\orcid{0000-0001-5966-1434}\inst{\ref{aff71}}
\and M.~Magliocchetti\orcid{0000-0001-9158-4838}\inst{\ref{aff52}}
\and G.~Mainetti\orcid{0000-0003-2384-2377}\inst{\ref{aff72}}
\and O.~Mansutti\orcid{0000-0001-5758-4658}\inst{\ref{aff22}}
\and O.~Marggraf\orcid{0000-0001-7242-3852}\inst{\ref{aff73}}
\and M.~Martinelli\orcid{0000-0002-6943-7732}\inst{\ref{aff35},\ref{aff74}}
\and N.~Martinet\orcid{0000-0003-2786-7790}\inst{\ref{aff37}}
\and F.~Marulli\orcid{0000-0002-8850-0303}\inst{\ref{aff6},\ref{aff2},\ref{aff25}}
\and R.~J.~Massey\orcid{0000-0002-6085-3780}\inst{\ref{aff75}}
\and N.~Mauri\orcid{0000-0001-8196-1548}\inst{\ref{aff38},\ref{aff25}}
\and E.~Medinaceli\orcid{0000-0002-4040-7783}\inst{\ref{aff2}}
\and S.~Mei\orcid{0000-0002-2849-559X}\inst{\ref{aff76},\ref{aff77}}
\and M.~Meneghetti\orcid{0000-0003-1225-7084}\inst{\ref{aff2},\ref{aff25}}
\and E.~Merlin\orcid{0000-0001-6870-8900}\inst{\ref{aff14}}
\and G.~Meylan\orcid{0000-0001-6503-0209}\inst{\ref{aff78}}
\and P.~Monaco\orcid{0000-0003-2083-7564}\inst{\ref{aff79},\ref{aff22},\ref{aff23},\ref{aff21}}
\and A.~Mora\orcid{0000-0002-1922-8529}\inst{\ref{aff80}}
\and M.~Moresco\orcid{0000-0002-7616-7136}\inst{\ref{aff6},\ref{aff2}}
\and C.~Moretti\orcid{0000-0003-3314-8936}\inst{\ref{aff22},\ref{aff21},\ref{aff23}}
\and L.~Moscardini\orcid{0000-0002-3473-6716}\inst{\ref{aff6},\ref{aff2},\ref{aff25}}
\and R.~Nakajima\orcid{0009-0009-1213-7040}\inst{\ref{aff73}}
\and C.~Neissner\orcid{0000-0001-8524-4968}\inst{\ref{aff81},\ref{aff34}}
\and S.-M.~Niemi\orcid{0009-0005-0247-0086}\inst{\ref{aff82}}
\and J.~W.~Nightingale\orcid{0000-0002-8987-7401}\inst{\ref{aff83}}
\and C.~Padilla\orcid{0000-0001-7951-0166}\inst{\ref{aff81}}
\and S.~Paltani\orcid{0000-0002-8108-9179}\inst{\ref{aff50}}
\and F.~Pasian\orcid{0000-0002-4869-3227}\inst{\ref{aff22}}
\and V.~Pettorino\orcid{0000-0002-4203-9320}\inst{\ref{aff82}}
\and A.~Pezzotta\orcid{0000-0003-0726-2268}\inst{\ref{aff20}}
\and S.~Pires\orcid{0000-0002-0249-2104}\inst{\ref{aff84}}
\and G.~Polenta\orcid{0000-0003-4067-9196}\inst{\ref{aff85}}
\and M.~Poncet\inst{\ref{aff86}}
\and L.~A.~Popa\inst{\ref{aff87}}
\and F.~Raison\orcid{0000-0002-7819-6918}\inst{\ref{aff55}}
\and A.~Renzi\orcid{0000-0001-9856-1970}\inst{\ref{aff88},\ref{aff89},\ref{aff2}}
\and J.~Rhodes\orcid{0000-0002-4485-8549}\inst{\ref{aff60}}
\and G.~Riccio\inst{\ref{aff18}}
\and I.~Risso\orcid{0000-0003-2525-7761}\inst{\ref{aff26},\ref{aff27},\ref{aff20}}
\and F.~Rizzo\orcid{0000-0002-9407-585X}\inst{\ref{aff22}}
\and E.~Romelli\orcid{0000-0003-3069-9222}\inst{\ref{aff22}}
\and M.~Roncarelli\orcid{0000-0001-9587-7822}\inst{\ref{aff2}}
\and B.~Rusholme\orcid{0000-0001-7648-4142}\inst{\ref{aff59}}
\and R.~Saglia\orcid{0000-0003-0378-7032}\inst{\ref{aff56},\ref{aff55}}
\and Z.~Sakr\orcid{0000-0002-4823-3757}\inst{\ref{aff90},\ref{aff91},\ref{aff92}}
\and A.~G.~S\'anchez\orcid{0000-0003-1198-831X}\inst{\ref{aff55}}
\and D.~Sapone\orcid{0000-0001-7089-4503}\inst{\ref{aff93}}
\and B.~Sartoris\orcid{0000-0003-1337-5269}\inst{\ref{aff55},\ref{aff22}}
\and P.~Schneider\orcid{0000-0001-8561-2679}\inst{\ref{aff73}}
\and T.~Schrabback\orcid{0000-0002-6987-7834}\inst{\ref{aff94}}
\and M.~Scodeggio\inst{\ref{aff32}}
\and A.~Secroun\orcid{0000-0003-0505-3710}\inst{\ref{aff51}}
\and E.~Sihvola\orcid{0000-0003-1804-7715}\inst{\ref{aff95}}
\and C.~Sirignano\orcid{0000-0002-0995-7146}\inst{\ref{aff88},\ref{aff89}}
\and G.~Sirri\orcid{0000-0003-2626-2853}\inst{\ref{aff25}}
\and L.~Stanco\orcid{0000-0002-9706-5104}\inst{\ref{aff89}}
\and J.-L.~Starck\orcid{0000-0003-2177-7794}\inst{\ref{aff84}}
\and P.~Tallada-Cresp\'{i}\orcid{0000-0002-1336-8328}\inst{\ref{aff33},\ref{aff34}}
\and A.~N.~Taylor\inst{\ref{aff39}}
\and H.~I.~Teplitz\orcid{0000-0002-7064-5424}\inst{\ref{aff96}}
\and I.~Tereno\orcid{0000-0002-4537-6218}\inst{\ref{aff48},\ref{aff97}}
\and N.~Tessore\orcid{0000-0002-9696-7931}\inst{\ref{aff47}}
\and S.~Toft\orcid{0000-0003-3631-7176}\inst{\ref{aff64},\ref{aff98}}
\and R.~Toledo-Moreo\orcid{0000-0002-2997-4859}\inst{\ref{aff99}}
\and F.~Torradeflot\orcid{0000-0003-1160-1517}\inst{\ref{aff34},\ref{aff33}}
\and I.~Tutusaus\orcid{0000-0002-3199-0399}\inst{\ref{aff13},\ref{aff100},\ref{aff91}}
\and J.~Valiviita\orcid{0000-0001-6225-3693}\inst{\ref{aff68},\ref{aff69}}
\and T.~Vassallo\orcid{0000-0001-6512-6358}\inst{\ref{aff22},\ref{aff54}}
\and G.~Verdoes~Kleijn\orcid{0000-0001-5803-2580}\inst{\ref{aff101}}
\and A.~Veropalumbo\orcid{0000-0003-2387-1194}\inst{\ref{aff20},\ref{aff27},\ref{aff26}}
\and D.~Vibert\orcid{0009-0008-0607-631X}\inst{\ref{aff37}}
\and Y.~Wang\orcid{0000-0002-4749-2984}\inst{\ref{aff59}}
\and J.~Weller\orcid{0000-0002-8282-2010}\inst{\ref{aff56},\ref{aff55}}
\and G.~Zamorani\orcid{0000-0002-2318-301X}\inst{\ref{aff2}}
\and E.~Zucca\orcid{0000-0002-5845-8132}\inst{\ref{aff2}}
\and G.~Daste\inst{\ref{aff37}}
\and M.~P\"ontinen\orcid{0000-0001-5442-2530}\inst{\ref{aff68}}}
										   
\institute{Dipartimento di Fisica e Astronomia, Universit\`a di Bologna, Via Gobetti 93/2, 40129 Bologna, Italy\label{aff1}
\and
INAF-Osservatorio di Astrofisica e Scienza dello Spazio di Bologna, Via Piero Gobetti 93/3, 40129 Bologna, Italy\label{aff2}
\and
School of Physics, HH Wills Physics Laboratory, University of Bristol, Tyndall Avenue, Bristol, BS8 1TL, UK\label{aff3}
\and
CEA Saclay, DFR/IRFU, Service d'Astrophysique, Bat. 709, 91191 Gif-sur-Yvette, France\label{aff4}
\and
Instituto de Astrof\'isica e Ci\^encias do Espa\c{c}o, Universidade do Porto, CAUP, Rua das Estrelas, PT4150-762 Porto, Portugal\label{aff5}
\and
Dipartimento di Fisica e Astronomia "Augusto Righi" - Alma Mater Studiorum Universit\`a di Bologna, via Piero Gobetti 93/2, 40129 Bologna, Italy\label{aff6}
\and
INAF-Osservatorio Astrofisico di Arcetri, Largo E. Fermi 5, 50125, Firenze, Italy\label{aff7}
\and
Dipartimento di Fisica e Astronomia, Universit\`{a} di Firenze, via G. Sansone 1, 50019 Sesto Fiorentino, Firenze, Italy\label{aff8}
\and
University of Trento, Via Sommarive 14, I-38123 Trento, Italy\label{aff9}
\and
Centro de Astrof\'{\i}sica da Universidade do Porto, Rua das Estrelas, 4150-762 Porto, Portugal\label{aff10}
\and
Instituto de Astrof\'{\i}sica de Canarias, E-38205 La Laguna, Tenerife, Spain\label{aff11}
\and
Universidad de La Laguna, Dpto. Astrof\'\i sica, E-38206 La Laguna, Tenerife, Spain\label{aff12}
\and
Institute of Space Sciences (ICE, CSIC), Campus UAB, Carrer de Can Magrans, s/n, 08193 Barcelona, Spain\label{aff13}
\and
INAF-Osservatorio Astronomico di Padova, Via dell'Osservatorio 5, 35122 Padova, Italy\label{aff14}
\and
School of Physical Sciences, The Open University, Milton Keynes, MK7 6AA, UK\label{aff15}
\and
INAF - Osservatorio Astronomico di Brera, via Emilio Bianchi 46, 23807 Merate, Italy\label{aff16}
\and
Universit\'e Lyon 1, CNRS/IN2P3, IP2I Lyon, Villeurbanne, France\label{aff17}
\and
INAF-Osservatorio Astronomico di Capodimonte, Via Moiariello 16, 80131 Napoli, Italy\label{aff18}
\and
Universit\'e Paris-Saclay, CNRS, Institut d'astrophysique spatiale, 91405, Orsay, France\label{aff19}
\and
INAF-Osservatorio Astronomico di Brera, Via Brera 28, 20122 Milano, Italy\label{aff20}
\and
IFPU, Institute for Fundamental Physics of the Universe, via Beirut 2, 34151 Trieste, Italy\label{aff21}
\and
INAF-Osservatorio Astronomico di Trieste, Via G. B. Tiepolo 11, 34143 Trieste, Italy\label{aff22}
\and
INFN, Sezione di Trieste, Via Valerio 2, 34127 Trieste TS, Italy\label{aff23}
\and
SISSA, International School for Advanced Studies, Via Bonomea 265, 34136 Trieste TS, Italy\label{aff24}
\and
INFN-Sezione di Bologna, Viale Berti Pichat 6/2, 40127 Bologna, Italy\label{aff25}
\and
Dipartimento di Fisica, Universit\`a di Genova, Via Dodecaneso 33, 16146, Genova, Italy\label{aff26}
\and
INFN-Sezione di Genova, Via Dodecaneso 33, 16146, Genova, Italy\label{aff27}
\and
Department of Physics "E. Pancini", University Federico II, Via Cinthia 6, 80126, Napoli, Italy\label{aff28}
\and
Dipartimento di Fisica, Universit\`a degli Studi di Torino, Via P. Giuria 1, 10125 Torino, Italy\label{aff29}
\and
INFN-Sezione di Torino, Via P. Giuria 1, 10125 Torino, Italy\label{aff30}
\and
INAF-Osservatorio Astrofisico di Torino, Via Osservatorio 20, 10025 Pino Torinese (TO), Italy\label{aff31}
\and
INAF-IASF Milano, Via Alfonso Corti 12, 20133 Milano, Italy\label{aff32}
\and
Centro de Investigaciones Energ\'eticas, Medioambientales y Tecnol\'ogicas (CIEMAT), Avenida Complutense 40, 28040 Madrid, Spain\label{aff33}
\and
Port d'Informaci\'{o} Cient\'{i}fica, Campus UAB, C. Albareda s/n, 08193 Bellaterra (Barcelona), Spain\label{aff34}
\and
INAF-Osservatorio Astronomico di Roma, Via Frascati 33, 00078 Monteporzio Catone, Italy\label{aff35}
\and
INFN -- Sezione di Napoli, Via Cinthia 6, 80126, Napoli, Italy\label{aff36}
\and
Aix-Marseille Universit\'e, CNRS, CNES, LAM, Marseille, France\label{aff37}
\and
Dipartimento di Fisica e Astronomia "Augusto Righi" - Alma Mater Studiorum Universit\`a di Bologna, Viale Berti Pichat 6/2, 40127 Bologna, Italy\label{aff38}
\and
Institute for Astronomy, University of Edinburgh, Royal Observatory, Blackford Hill, Edinburgh EH9 3HJ, UK\label{aff39}
\and
Jodrell Bank Centre for Astrophysics, Department of Physics and Astronomy, University of Manchester, Oxford Road, Manchester M13 9PL, UK\label{aff40}
\and
European Space Agency/ESRIN, Largo Galileo Galilei 1, 00044 Frascati, Roma, Italy\label{aff41}
\and
ESAC/ESA, Camino Bajo del Castillo, s/n., Urb. Villafranca del Castillo, 28692 Villanueva de la Ca\~nada, Madrid, Spain\label{aff42}
\and
Institut de Ci\`{e}ncies del Cosmos (ICCUB), Universitat de Barcelona (IEEC-UB), Mart\'{i} i Franqu\`{e}s 1, 08028 Barcelona, Spain\label{aff43}
\and
Instituci\'o Catalana de Recerca i Estudis Avan\c{c}ats (ICREA), Passeig de Llu\'{\i}s Companys 23, 08010 Barcelona, Spain\label{aff44}
\and
Institut de Ciencies de l'Espai (IEEC-CSIC), Campus UAB, Carrer de Can Magrans, s/n Cerdanyola del Vall\'es, 08193 Barcelona, Spain\label{aff45}
\and
Universit\'e Lyon 1, CNRS/IN2P3, IUF, IP2I Lyon, Villeurbanne, France \label{aff46}
\and
Mullard Space Science Laboratory, University College London, Holmbury St Mary, Dorking, Surrey RH5 6NT, UK\label{aff47}
\and
Departamento de F\'isica, Faculdade de Ci\^encias, Universidade de Lisboa, Edif\'icio C8, Campo Grande, PT1749-016 Lisboa, Portugal\label{aff48}
\and
Instituto de Astrof\'isica e Ci\^encias do Espa\c{c}o, Faculdade de Ci\^encias, Universidade de Lisboa, Campo Grande, 1749-016 Lisboa, Portugal\label{aff49}
\and
Department of Astronomy, University of Geneva, ch. d'Ecogia 16, 1290 Versoix, Switzerland\label{aff50}
\and
Aix-Marseille Universit\'e, CNRS/IN2P3, CPPM, Marseille, France\label{aff51}
\and
INAF-Istituto di Astrofisica e Planetologia Spaziali, via del Fosso del Cavaliere, 100, 00100 Roma, Italy\label{aff52}
\and
Department of Physics, University of Oxford, Keble Road, Oxford OX1 3RH, UK\label{aff53}
\and
University Observatory, LMU Faculty of Physics, Scheinerstr.~1, 81679 Munich, Germany\label{aff54}
\and
Max Planck Institute for Extraterrestrial Physics, Giessenbachstr. 1, 85748 Garching, Germany\label{aff55}
\and
Universit\"ats-Sternwarte M\"unchen, Fakult\"at f\"ur Physik, Ludwig-Maximilians-Universit\"at M\"unchen, Scheinerstr.~1, 81679 M\"unchen, Germany\label{aff56}
\and
National Research Council, Herzberg Astronomy and Astrophysics Research Centre, 5071 W. Saanich Rd. Victoria, BC, V9E 2E7, Canada\label{aff57}
\and
Institute of Theoretical Astrophysics, University of Oslo, P.O. Box 1029 Blindern, 0315 Oslo, Norway\label{aff58}
\and
Caltech/IPAC, 1200 E. California Blvd., Pasadena, CA 91125, USA\label{aff59}
\and
Jet Propulsion Laboratory, California Institute of Technology, 4800 Oak Grove Drive, Pasadena, CA, 91109, USA\label{aff60}
\and
School of Physics and Astronomy, Lancaster University, Lancaster, LA1 4YB, UK\label{aff61}
\and
Felix Hormuth Engineering, Goethestr. 17, 69181 Leimen, Germany\label{aff62}
\and
Technical University of Denmark, Elektrovej 327, 2800 Kgs. Lyngby, Denmark\label{aff63}
\and
Cosmic Dawn Center (DAWN)\label{aff64}
\and
Max-Planck-Institut f\"ur Astronomie, K\"onigstuhl 17, 69117 Heidelberg, Germany\label{aff65}
\and
NASA Goddard Space Flight Center, Greenbelt, MD 20771, USA\label{aff66}
\and
Department of Physics and Astronomy, University College London, Gower Street, London WC1E 6BT, UK\label{aff67}
\and
Department of Physics, P.O. Box 64, University of Helsinki, 00014 Helsinki, Finland\label{aff68}
\and
Helsinki Institute of Physics, Gustaf H{\"a}llstr{\"o}min katu 2, University of Helsinki, 00014 Helsinki, Finland\label{aff69}
\and
Laboratoire d'etude de l'Univers et des phenomenes eXtremes, Observatoire de Paris, Universit\'e PSL, Sorbonne Universit\'e, CNRS, 92190 Meudon, France\label{aff70}
\and
SKAO, Jodrell Bank, Lower Withington, Macclesfield SK11 9FT, UK\label{aff71}
\and
Centre de Calcul de l'IN2P3/CNRS, 21 avenue Pierre de Coubertin 69627 Villeurbanne Cedex, France\label{aff72}
\and
Universit\"at Bonn, Argelander-Institut f\"ur Astronomie, Auf dem H\"ugel 71, 53121 Bonn, Germany\label{aff73}
\and
INFN-Sezione di Roma, Piazzale Aldo Moro, 2 - c/o Dipartimento di Fisica, Edificio G. Marconi, 00185 Roma, Italy\label{aff74}
\and
Department of Physics, Institute for Computational Cosmology, Durham University, South Road, Durham, DH1 3LE, UK\label{aff75}
\and
Universit\'e Paris Cit\'e, CNRS, Astroparticule et Cosmologie, 75013 Paris, France\label{aff76}
\and
CNRS-UCB International Research Laboratory, Centre Pierre Bin\'etruy, IRL2007, CPB-IN2P3, Berkeley, USA\label{aff77}
\and
Institute of Physics, Laboratory of Astrophysics, Ecole Polytechnique F\'ed\'erale de Lausanne (EPFL), Observatoire de Sauverny, 1290 Versoix, Switzerland\label{aff78}
\and
Dipartimento di Fisica - Sezione di Astronomia, Universit\`a di Trieste, Via Tiepolo 11, 34131 Trieste, Italy\label{aff79}
\and
Telespazio UK S.L. for European Space Agency (ESA), Camino bajo del Castillo, s/n, Urbanizacion Villafranca del Castillo, Villanueva de la Ca\~nada, 28692 Madrid, Spain\label{aff80}
\and
Institut de F\'{i}sica d'Altes Energies (IFAE), The Barcelona Institute of Science and Technology, Campus UAB, 08193 Bellaterra (Barcelona), Spain\label{aff81}
\and
European Space Agency/ESTEC, Keplerlaan 1, 2201 AZ Noordwijk, The Netherlands\label{aff82}
\and
School of Mathematics, Statistics and Physics, Newcastle University, Herschel Building, Newcastle-upon-Tyne, NE1 7RU, UK\label{aff83}
\and
Universit\'e Paris-Saclay, Universit\'e Paris Cit\'e, CEA, CNRS, AIM, 91191, Gif-sur-Yvette, France\label{aff84}
\and
Space Science Data Center, Italian Space Agency, via del Politecnico snc, 00133 Roma, Italy\label{aff85}
\and
Centre National d'Etudes Spatiales -- Centre spatial de Toulouse, 18 avenue Edouard Belin, 31401 Toulouse Cedex 9, France\label{aff86}
\and
Institute of Space Science, Str. Atomistilor, nr. 409 M\u{a}gurele, Ilfov, 077125, Romania\label{aff87}
\and
Dipartimento di Fisica e Astronomia "G. Galilei", Universit\`a di Padova, Via Marzolo 8, 35131 Padova, Italy\label{aff88}
\and
INFN-Padova, Via Marzolo 8, 35131 Padova, Italy\label{aff89}
\and
Instituto de F\'isica Te\'orica UAM-CSIC, Campus de Cantoblanco, 28049 Madrid, Spain\label{aff90}
\and
Institut de Recherche en Astrophysique et Plan\'etologie (IRAP), Universit\'e de Toulouse, CNRS, UPS, CNES, 14 Av. Edouard Belin, 31400 Toulouse, France\label{aff91}
\and
Universit\'e St Joseph; Faculty of Sciences, Beirut, Lebanon\label{aff92}
\and
Departamento de F\'isica, FCFM, Universidad de Chile, Blanco Encalada 2008, Santiago, Chile\label{aff93}
\and
Universit\"at Innsbruck, Institut f\"ur Astro- und Teilchenphysik, Technikerstr. 25/8, 6020 Innsbruck, Austria\label{aff94}
\and
Department of Physics and Helsinki Institute of Physics, Gustaf H\"allstr\"omin katu 2, University of Helsinki, 00014 Helsinki, Finland\label{aff95}
\and
Infrared Processing and Analysis Center, California Institute of Technology, Pasadena, CA 91125, USA\label{aff96}
\and
Instituto de Astrof\'isica e Ci\^encias do Espa\c{c}o, Faculdade de Ci\^encias, Universidade de Lisboa, Tapada da Ajuda, 1349-018 Lisboa, Portugal\label{aff97}
\and
Niels Bohr Institute, University of Copenhagen, Jagtvej 128, 2200 Copenhagen, Denmark\label{aff98}
\and
Universidad Polit\'ecnica de Cartagena member of European University of Technology EUt+, Departamento de Electronica y Tecnolog\'ia de Computadoras, Plaza del Hospital 1, Cartagena, 30202, Spain\label{aff99}
\and
Institut d'Estudis Espacials de Catalunya (IEEC),  Edifici RDIT, Campus UPC, 08860 Castelldefels, Barcelona, Spain\label{aff100}
\and
Kapteyn Astronomical Institute, University of Groningen, PO Box 800, 9700 AV Groningen, The Netherlands\label{aff101}}    

\abstract{
  The Near-Infrared Spectrometer and Photometer of \Euclid observes in slitless mode, which means that it is susceptible to technical challenges different from those in ground-based data. Some of the issues are failed decontamination due to neighbouring sources and cosmic-ray residuals. Surveys by \Euclid will provide millions of spectra per data release, requiring automated validation.
  We present \texttt{Anomalus}, an unsupervised framework that ranks \Euclid 1D spectra by how anomalous they are, whether technical or scientific, and apply it to the 2.86 million spectra of the Euclid Deep Field North in Data Release 1.
  Two variational autoencoders, one spectral and one that also reconstructs the photometry, are trained with a loss weighted by the pixel quality flags and dither counts. Their nine scores form three views: spectrum, latent, and photometric. Fisher's method combines them into a consensus ranking, reported with one percentile and one alarm per view. We validate the ranking with injected anomalies, a pure-noise test, reproducibility between trainings, blind visual inspection, and spectra with a confirmed redshift.
  The top 1\% of our catalogue is enriched in spectra without a galaxy redshift (4.2 times), quasars (7.4 times, and about 30 times for visually confirmed active galactic nuclei), and VIS drop-outs (3.0 times). The top 5\% of the consensus contains 6.5\% of the spectra with a confirmed redshift. We provide a catalogue with individual scores, ranks, and views, so that one can optimise their search and analyse the data.  
  Using \texttt{Anomalus}, we provide a reproducible ranking for the quality control of the spectroscopic pipeline and a pre-filter for technical anomalies and rare classes.}

  
  \titlerunning{\texttt{Anomalus}, a deep learning framework for anomaly detection}
  \authorrunning{P.~A.~C.~Cunha et al.}
  
  \maketitle


\section{\label{sc:Intro}Introduction}

\Euclid is an optical and near-infrared (NIR) mission of the European Space Agency (ESA; \citealt{Laureijs11}), whose instruments and scientific goals are described in \citet{EuclidSkyOverview}. During its mission of about six years, \Euclid will carry out the Euclid Wide Survey \citep[EWS;][]{Scaramella-EP1}, covering at least $\num{14000}\,\mathrm{deg}^2$ of the extragalactic sky. It will also carry out the Euclid Deep Survey, with repeated visits to the three Euclid Deep Fields (EDFs), North, South, and Fornax, whose design areas are $20.0$, $22.7$, and $10.0\,\mathrm{deg}^2$. These fields will reach up to about two magnitudes deeper than the EWS \citep{DR1-TP027}. 

Unlike spectroscopic surveys that use slits or fibres, the Near-Infrared Spectrometer and Photometer \citep[NISP;][]{EuclidSkyNISP} observes in slitless mode. A grism disperses the whole field of view onto the detectors, so that every source in the field is observed at once. The extraction of 1D spectra from the observed 2D spectral images is based on complex processing steps implemented in the \Euclid SIR spectroscopic processing function (Euclid Collaboration: Scodeggio et al., in prep.). A known difficulty is the separation, or decontamination, of overlapping slitless spectra (\citealt{Q1-TP006,2026A&A...706A.180B}; Euclid Collaboration: Scodeggio et al., in prep.).

Each data release will contain millions of spectra and Data Release 1 (DR1) alone contains more than 170 million spectra, observed with the blue and red grisms \citep{DR1-TP024}. Even with careful extraction, some spectra and photometry are affected by external or technical problems, which we refer to hereafter as technical anomalies. These include failed decontamination in crowded fields, continuum jumps from imperfect background subtraction, unmasked cosmic-ray residuals, zeroth-order contamination, and residual detector persistence (e.g., \citealt{Q1-TP006,DR1-TP025,DR1-TP038}; Euclid Collaboration: Scodeggio et al., in prep.). Leaving these sources unflagged can bias and contaminate scientific analyses.

Unsupervised anomaly detection learns what typical data look like and ranks the rest by how far they depart from it. Linear methods, such as principal component analysis (PCA), capture the global variance of spectra \citep[e.g.,][]{1987ASSL..131.....M,1995AJ....110.1071C,2013MNRAS.428.1424M}, but not their nonlinear structure. Deep autoencoders, on the other hand, compress the input through a nonlinear bottleneck and learn to reconstruct the typical data \citep{10.1145/3439950}. However, a single autoencoder can be sensitive to noise and give unstable latent representations \citep{2025arXiv250113864B}. A potential solution is the use of ensembles that combine several models or latent projections to improve model accuracy \citep{2024arXiv240513031P}.

Unsupervised machine learning is now applied to many large astronomical data sets \citep[e.g.,][and references therein]{2017MNRAS.465.4530B,2019MNRAS.487.2874I,10.1093/mnras/staa1647,2023MNRAS.526.3072B,2023RSOS...1021454S,2024A&C....4800851F}. In spectroscopic and photometric surveys, it has been used to select unusual sources \citep{2025A&A...703A.242O,2025MNRAS.543..691Z,2026MNRAS.547ag010N,ronceray2026benchmarking} and to denoise spectra with a high signal-to-noise ratio \citep[S/N;][]{2023MNRAS.526.3037S}. For example, variational autoencoders \citep[VAEs;][]{2013arXiv1312.6114K,rezende2014stochastic} have been used to compress spectra and isolate outliers in large surveys \citep{2026MNRAS.547ag010N}, and autoregressive foundation models to learn joint embeddings of images and spectra for anomaly searches \citep{Q1-SP049}. Dual-encoder architectures and counterfactual learning separate physical signals from instrumental artefacts and noise in surveys \citep{2026arXiv260409787M}. Other approaches include convolutional architectures, such as \texttt{SPENDER}, which compresses spectra and handles problems of the spectral extraction directly \citep{2023AJ....166...74M}, and spectral tokenisers, which bring spectra of different resolutions and instruments into a common representation and so help with domain adaptation \citep{2025arXiv251017959S}.

In the literature, anomaly searches in other surveys show a consistent pattern, with the highest-ranked objects often being data or technical problems. In the Dark Energy Spectroscopic Instrument (DESI) Bright Galaxy Survey, 18.5\% of the 200 strongest outliers show calibration or sky-subtraction anomalies \citep{2023ApJ...956L...6L}. In DESI DR2, two thirds of the visually inspected outlier candidates show anomalies consistent with known reduction and calibration effects, most of them without a pipeline quality flag \citep{2026arXiv260621035T}. Similarly, part of the anomalies in the light curves of the Zwicky Transient Facility come from image artefacts that survive the standard flags \citep{2021AJ....162..206S}. To avoid this, outlier searches in Sloan Digital Sky Survey spectra mask poor sky subtraction and calibration errors before the search \citep{2017MNRAS.465.4530B}. When several detectors are complementary, their detections are combined rather than averaged. For example, the DESI quasar (QSO) selection adds dedicated classifiers to the redshift pipeline to recover the quasars that the pipeline misses \citep{2023AJ....165..124A}.

Typically, machine learning frameworks use the 1D spectrum and not the more detailed information provided by the spectroscopic pipeline \citep[e.g.,][]{2019MNRAS.490.5503L, 2024MNRAS.533.1976M}. In this work, we present \texttt{Anomalus}, an unsupervised framework that ranks \Euclid 1D spectra by how anomalous they are, with technical anomalies as its first target and integrating pixel-level quality flags from SIR. \texttt{Anomalus} combines two autoencoders, one spectral and one multi-modal that also reconstructs the photometry, and uses the quality flags and the number of dithers of every pixel in the training loss. Ensembles of models can combine several detectors, reduce the dependence on any single one, and generalise better \citep{hansen1990neural,dietterich2000ensemble,zimek2014ensembles}. A rank-based consensus of their scores is created and can be used to select and identify anomalies \citep{campos2016evaluation}. Since a consensus score can dilute an anomaly that only one detector sees, and autoencoders of similar structure tend to give similar scores \citep{chen2017outlier}, we also provide the score of each of its views, defined below, and we test what each of them detects.

Throughout this paper, a spectrum is `anomalous' for our models in one of three ways: its latent representation lies far from those of most training spectra; it is reconstructed poorly; or its photometry disagrees with what its spectrum predicts. These three cases define the latent, spectrum, and photometric views of Sect.\,\ref{sec:views}. An anomaly can be technical, such as data corruption, cosmic-ray traces, or instrumental errors. It can also be scientific, that is, a source that is rare in the training sample (e.g., an extreme emission-line galaxy, \citealt{2015A&A...578A.105A}, or an unusual quasar spectrum, \citealt{2012A&A...541A..77M}). Our ranking is defined to find both kinds (Sect.\,\ref{sec:composition}) but does not distinguish them. For this, one needs to examine the views and the catalogue columns, or to inspect the spectra visually.

This paper is organised as follows. Section\,\ref{sc:Data} describes the \Euclid DR1 data and preprocessing, Sect.\,\ref{sc:methodology} presents the two models and weighted loss, and Sect.\,\ref{sec:anomaly_scoring} defines the anomaly scores, views, and consensus ranking. Section\,\ref{sec:validation_design} details the validation tests, Sect.\,\ref{sec:Results} evaluates ranking performance, and Sect.\,\ref{sec:content} analyses the EDF North (EDF-N) catalogue and practical selections. We discuss the results in Sect.\,\ref{sec:Discussion} and conclude in Sect.\,\ref{sec:Conclusions}. Appendices\,\ref{pre_processing_tests}--\ref{app:composition_rankings} give the stage-0 and preprocessing tests, the architectures, the VAE, the catalogue columns, the selection of the models and of the latent-space scores, the injected anomalies, individual sources, and the composition of the rankings.

\section{\label{sc:Data}Data and preprocessing}

\subsection{Spectroscopic and photometric data}

We use the photometric and 1D spectroscopic data of \Euclid DR1 in EDF-N \citep[centred at RA = \ra{17;58;55.9} and Dec = \ang{66;01;03.7};][]{DR1-TP001, DR1-TP027}, whose design area, where the full depth will be reached, is $20\,\mathrm{deg}^2$. DR1 includes 11 of the 40 visits planned for this field, eight with the red grism (RGS) and three with the blue grism, and covers $30.6\,\mathrm{deg}^2$ with at least one dither \citep{DR1-TP027}. Each red-grism visit consists of observing sequences of four dithered exposures, dispersed in different directions, so that a source can receive up to 32 red-grism exposures, or more where field pointings overlap (up to 35 in our catalogue). In this work, we only use the red-grism spectra to ensure higher data quality and depth. The SIR processing function extracts a 1D spectrum from each decontaminated dispersed exposure and combines the dithers of each source with outlier rejection and inverse-variance weighting (\citealt{Q1-TP006}; Euclid Collaboration: Scodeggio et al., in prep.). The number of dithers that enter the combination varies along the spectrum and between sources. In our catalogue, the median number of dithers per pixel is 19, with 5\% and 95\% quantiles of 4 and 24 and a maximum of 35.

The spectroscopic data are obtained with the NISP red grisms (RGS000 and RGS180), covering $1190\text{--}1900\,\mathrm{nm}$ in 531 pixels of $1.34\,\mathrm{nm}$ at a resolving power $R = \lambda/\Delta\lambda > 480$ (Euclid Collaboration: Scodeggio et al., in prep.). Each source has a calibrated 1D spectrum with wavelength, flux, flux variance, per-pixel dither count, and a quality bitmask that identifies unreliable spectral measurements.

The photometric data come from the \Euclid MERge Processing Function catalogue \citep[MER;][]{DR1-TP009}, which provides fluxes and their uncertainties, quality flags, and morphological information for all sources detected in EDF-N. The MER catalogue provides photometric coverage across the four \Euclid bands: the optical \IE band from the VIS instrument ($\lambda = 0.53\text{--}0.92\,\micron$; \citealt{EuclidSkyVIS, DR1-TP002}); and the NIR \YE, \JE, and \HE bands from NISP ($\lambda = 0.95\text{--}2.02\,\micron$; \citealt{EuclidSkyNISP, DR1-TP003}). 

In EDF-N, ground-based $griz$ photometry from the Hyper Suprime-Cam \citep[HSC;][]{Q1-TP004,DR1-TP006} supplements the \Euclid bands and is homogenised by MER. Because HSC observed EDF-N with two generations of the $r$ and $i$ filters, MER delivers them separately ($r$, $r_2$, $i$, and $i_2$; \citealt{DR1-TP009,DR1-TP012}). In our sample, the newer $r_2$ and $i_2$ bands cover 96\% and 97\% of sources, against 25\% and 13\% for $r$ and $i$. We therefore use $g$, $r_2$, $i_2$, and $z$ without combining filter generations, avoiding cross-filter calibration corrections \citep[unlike the DR1 classification pipeline, which combines them by inverse-variance weighting while keeping them separate for photometric redshifts;][]{DR1-TP011}.

For the multi-modal component of \texttt{Anomalus}, we cross-match the spectroscopic catalogue with the MER photometric catalogue. We use aperture fluxes measured in a circular aperture matching one full width at half maximum (1-FWHM) of the largest point-spread function among the homogenised bands at each source position \citep{DR1-TP009}, from the \Euclid VIS (\IE) and NIR (\YE, \JE, \HE, and NIR stack) bands, supplemented by the HSC $g$, $r_2$, $i_2$, and $z$ photometry.

\subsection{\label{sec:feature_eng}Feature engineering and data processing}

\subsubsection{Mathematical data filtering}

\begin{figure*}
  \sidecaption
  \includegraphics[width=12cm]{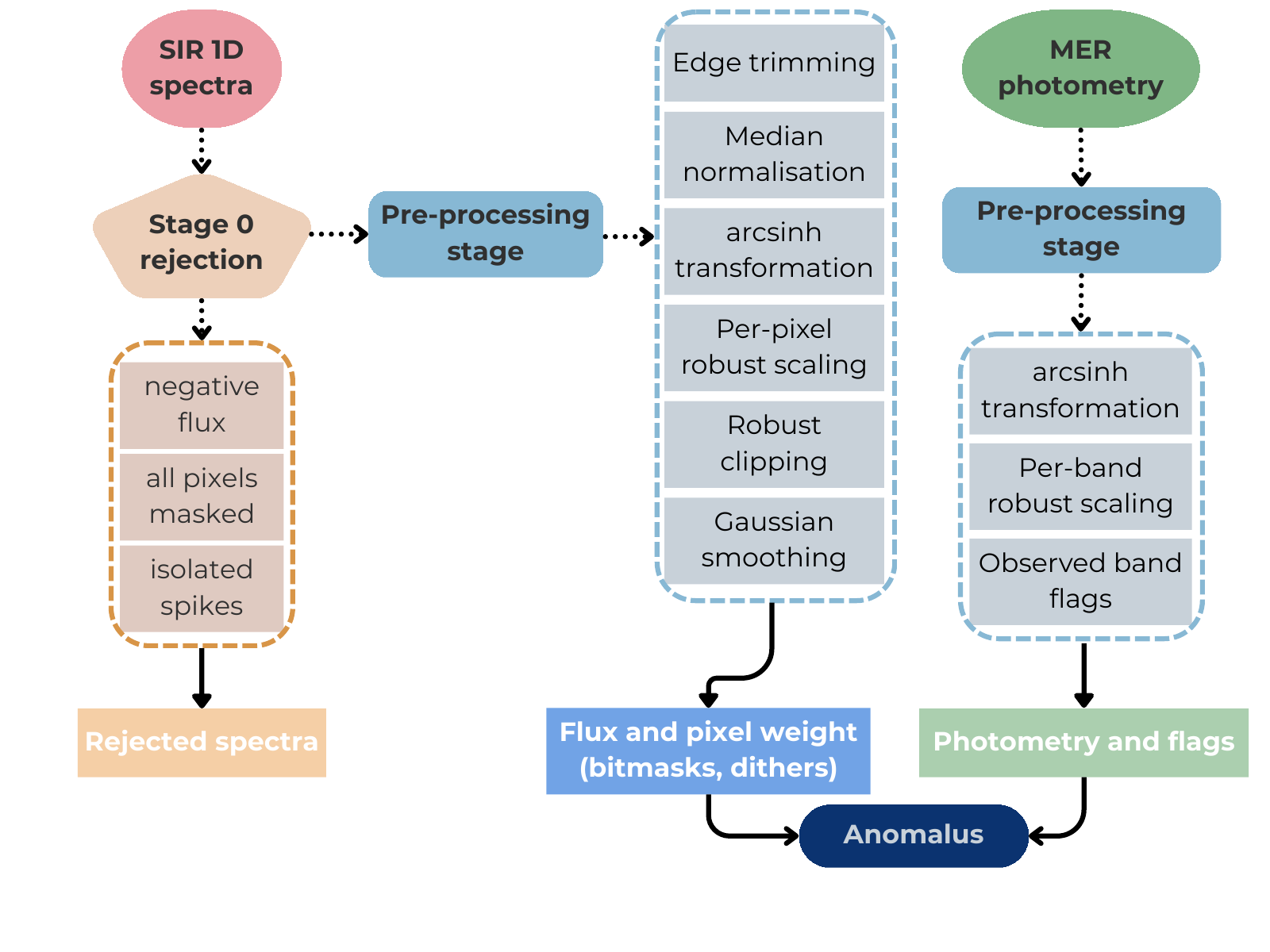}
  \caption{Diagram of stage 0 and preprocessing in \texttt{Anomalus}. Spectra rejected by stage 0 are kept as a separate sample and not ranked. The remaining spectra are trimmed, normalised by their median, compressed with $\operatorname{arcsinh}$, robustly scaled and clipped per pixel, and smoothed. The photometry is transformed band by band, and a binary flag per band is created to mark whether it is observed. The models receive the flux, one weight per pixel built from the bitmasks and the number of dithers, and the photometry.}
  \label{fig:preprocessing_diagram}
\end{figure*}

Before training or evaluating any machine learning model, the input data go through a deterministic quality-control step (stage 0; Fig.\,\ref{fig:preprocessing_diagram}). Its purpose is to remove spectra whose failure can be detected without a model, so that they do not enter the training sample. Usable pixels are those with a finite flux and not flagged as \texttt{NOT\_USE} or \texttt{EXT\_PBR} by the SIR pipeline (see table\,2 of Euclid Collaboration: Scodeggio et al., in prep., where \texttt{NOT\_USE} marks pixels that could not be computed and \texttt{EXT\_PBR} suspicious extractions). A spectrum is rejected if more than $5\%$ of its usable pixels have flux below $-0.01\times 10^{-16}\,\mathrm{erg\,s^{-1}\,cm^{-2}\,\text{\AA}^{-1}}$, more than $1.5\%$ of its usable pixels are isolated spikes, or no usable pixels remain.

To separate single-pixel cosmic rays from resolved emission lines, a spike is defined as a usable pixel that departs by more than $6\sigma$ from a seven-pixel running median, with both adjacent pixels usable and carrying less than half of its excess. Here, $\sigma$ is the per-spectrum noise estimated from the median absolute deviation (MAD) of the second difference $d_{2,j} = f_j - (f_{j-1} + f_{j+1})/2$ over usable pixel triples, $\sigma = 1.4826\,\mathrm{MAD}(d_2)/\sqrt{1.5}$, where 1.4826 scales the MAD to the standard deviation of Gaussian noise and $\sqrt{1.5}$ is the standard deviation of $d_2$ for uncorrelated noise of unit variance. In \texttt{Anomalus}, all thresholds have a default value that can be adapted by the user. In our tests on EDF-N, varying the spike thresholds to neighbouring settings keeps the percentage of rejected spectra between 7.9\% and 8.7\%, around the adopted 8.1\% (Appendix\,\ref{pre_processing_tests}).

Of the \num{3111371} EDF-N DR1 spectra, stage 0 rejects \num{251719} (8.1\%), leaving \num{2859652} spectra in our catalogue. The rejected spectra are mostly faint spectra with over-subtracted backgrounds. Across the full input sample, the negative-flux and all-masked criteria reject 7.6\% of the spectra, and the isolated-spike criterion rejects an additional 0.5\% (Appendix\,\ref{pre_processing_tests}). Instead of discarding them, we keep these spectra as a separate sample, not used for training and not ranked, which can be inspected by the user.

\subsubsection{Data transformation}

\texttt{Anomalus} uses the spectra on the observed-frame wavelength grid, as delivered by the SIR pipeline (531 pixels for RGS), without resampling, binning, or de-redshifting to the rest frame. To mitigate edge effects at the detector margins, we trim the outer 15 pixels on each side, giving an input of 501 pixels per spectrum ($1210\text{--}1880\,\mathrm{nm}$). The trimming size can also be changed according to one's needs.

The spectra that pass stage 0 are then transformed through the same sequence of steps for every model. We fit all preprocessing statistics (the continuum-level floor, the scaler, and the clipping bounds) once on the training spectra that pass stage 0, and apply them unchanged to the full sample. Thus, the transformation of a spectrum is independent of the other spectra in the sample. As defined in stage 0, usable pixels are those with a finite flux and neither \texttt{NOT\_USE} nor \texttt{EXT\_PBR} set. The S/N calculation (Sect.\,\ref{sec:views}) and the local residual metric (a sliding-window search for narrow features in the reconstruction residual; Sect.\,\ref{sec:local}) use their own pixel-validity definitions.

Each spectrum that enters the framework goes through the same feature engineering procedure:

\begin{enumerate}
  \item Level normalisation: each spectrum is divided by the median of its usable flux, so that our models learn spectral shapes rather than brightness. To prevent faint, noise-dominated spectra from being distorted by near-zero continuum levels, we floor the median at the fifth percentile of the positive medians in the training sample.
  \item $\operatorname{arcsinh}$ dynamic range compression: the $\operatorname{arcsinh}(x)$ transformation behaves linearly for $\vert x\vert \lesssim 1$ and logarithmically for $\vert x\vert \gg 1$, compressing bright emission lines while keeping negative background fluctuations.
  \item Robust standardisation: each wavelength channel is standardised with a \texttt{RobustScaler} \citep{pedregosa2011} fitted on the usable pixels of the training spectra, which sets its median to 0 and its interquartile range to 1. The median and the interquartile range are less sensitive to emission lines and defects than the mean and the standard deviation, so we use them instead.
  \item Robust clipping: the standardised fluxes are clipped symmetrically at $\pm L$, where $L$ is the larger absolute value of the 0.1\% and 99.9\% quantiles of the usable training pixels widened by an empirical 20\% margin, and capped at $20$ as a safeguard against corrupted data sets. For EDF-N this gives $\pm 9.05$, so the safeguard cap is inactive. Extreme fluxes are capped rather than masked so that strong outliers do not destabilise training while their wavelength position is retained.
  \item Gaussian smoothing: we apply a Gaussian filter with $\sigma = 1$ pixel to the input of both models. It raised the sensitivity to injected anomalies and lowered the false alarms from noise. See Appendix\,\ref{app:preproc_tests} for motivation and additional tests.
\end{enumerate}

Photometric data ingestion is an optional complementary feature of the \texttt{Anomalus} pipeline, based on the input data. When it is enabled, it cross-matches the tabular catalogue with the spectroscopic sample by source identifier. Of the nine 1-FWHM aperture fluxes described above, a band is treated as missing when its flux or its uncertainty is not finite, or when the uncertainty is not positive. In EDF-N, this is the case for 4.3\% of the objects in HSC $r_2$, 2.6\% in $i_2$, about 2.5\% in $g$ and $z$, and at most 0.3\% in the \Euclid bands. A missing band can reflect the coverage of the ground-based survey or the nature of the source, so it is not imputed but flagged (Appendix\,\ref{app:preproc_tests}). The observed fluxes are transformed with $\operatorname{arcsinh}$ and robust scaling, mapping the median of the observed training values to zero and the interquartile range to unity, negative fluxes included. The model receives the nine scaled fluxes, with missing bands set to zero, together with nine binary flags marking which bands are observed, forming an 18-element dimensionless photometric vector. Within the hybrid architecture, a dense encoder projects this vector into a 128-dimensional embedding, which is fused with the 128-dimensional spectral embedding via a single-token attention projection \citep{ashish2017attention} and concatenation before mapping to the shared latent space (Appendix\,\ref{app:architectures}).

The models do not receive the bitmasks and dither counts directly. Instead, both are combined into a single weight per pixel, set to zero where fewer than two dithers cover the pixel (Sect.\,\ref{weighted_loss}). Each model thus receives two channels per pixel, flux and weight, and the same weight enters the reconstruction loss; the \texttt{HybridVAE} additionally receives the 18-element photometric vector described above.

\section{\label{sc:methodology}Methodology}

Unsupervised anomaly detection inherits the inductive biases and blind spots of the model on which it is trained. To reduce dependence on a single model's blind spots, we combine a set of scores from two deep learning models \citep[e.g.,][]{2016MNRAS.460.3152Z,2022A&A...666A..87C,Humphrey-EP22,2024A&A...687A.269C,2025A&A...701A.223V}. The first is a variational autoencoder with dilated 1D convolutions, using only the spectral data. The second is a dual-branch multi-modal variational autoencoder that fuses the spectral and photometric representations (Appendices\,\ref{app:architectures} and \ref{app:vae}). We assume that anomalies, whether technical errors or astrophysical sources, are either poorly reconstructed or located in sparse regions of the latent space.

\subsection{Overview}
\label{sec:overview}

\begin{figure*}
  \sidecaption
  \includegraphics[width=12cm]{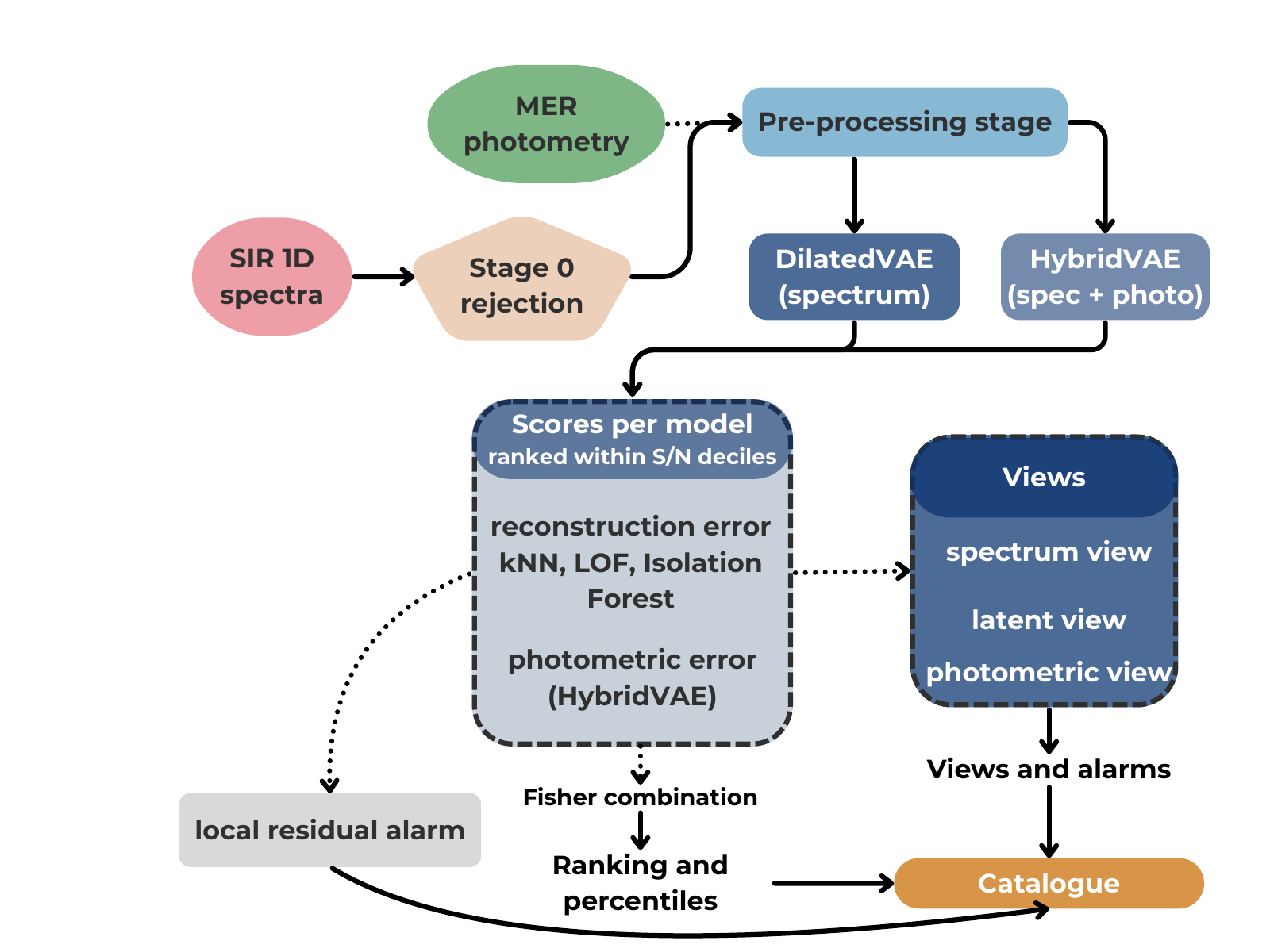}
  \caption{\texttt{Anomalus} framework. After stage 0 and the preprocessing, two models score every spectrum, the \texttt{DilatedVAE} from the spectrum and the \texttt{HybridVAE} from the spectrum and the photometry. Their scores, namely the reconstruction errors, the latent-space scores, and the photometric error, are ranked within S/N deciles. Fisher's method \citep{fisher1925} combines them into the consensus ranking, and the views give one percentile and one alarm per view. The local residual alarm is reported, but it is not part of the ranking.}
  \label{fig:Anomalus_diagram}
\end{figure*}

The \texttt{Anomalus} framework has four steps (Fig.\,\ref{fig:Anomalus_diagram}): (1) stage-0 quality control and preprocessing (described in Sect.\,\ref{sec:feature_eng}); (2) training of our two models on a random subset of \num{100000} spectra of the field (Sect.\,\ref{sec:training} for the sample size); (3) inference on the full sample and computation of the scores of every model (Sect.\,\ref{sec:anomaly_scoring}); and (4) construction of our catalogue, which contains the consensus ranking, the three view percentiles, the local residual percentile, and the alarm flags (Sects.\,\ref{sec:views} and \ref{sec:consensus}). The catalogue is a ranking, so one can select the fraction of the sample to inspect or remove (Appendix\,\ref{app:catalogue_columns} and Table\,\ref{tab:catalogue_columns_all}).

\subsection{\label{sec:ensemble_architectures}Models}

Both models are VAEs (Appendix\,\ref{app:vae}) that compress each spectrum into a latent representation (ten dimensions for the spectrum-only model, and sixteen for the multi-modal model). Within this latent space, atypical objects are expected to lie far from most of the sample, so that outliers can be identified with distance and density estimates \citep[e.g.,][]{2016AJ....152...71N,2021A&C....3600481L,2022RAA....22h5006H}. While the two models are described in Appendix\,\ref{app:architectures}, here we present a brief description.

\begin{itemize}
\item Dilated convolutional VAE (\texttt{DilatedVAE}): local receptive fields and shared weights extract multi-scale features from the 1D spectra \citep{lecun2015deep}. Stacking convolutional layers with decreasing kernel sizes separates emission and absorption lines from the spectrum continuum \citep[e.g.,][]{2018MNRAS.475.4739I,2025ApJ...988..139P}. Dilated convolutions are used to widen the receptive field without losing resolution \citep{yu2016dilated,2020arXiv201109744L}.
\item Multi-modal VAE (\texttt{HybridVAE}): a spectral branch and a photometric branch are projected to 128 dimensions and fused via a single-token attention projection and concatenation into a shared latent space, and the decoder reconstructs both modalities \citep[cf.][]{2026ApJ...998..189Z, 2025ApJ...988..139P}. This model provides the photometric view and uses the combined spectrophotometric information.
\end{itemize}

\subsection{\label{weighted_loss}Weighted reconstruction loss}

Standard loss functions treat every pixel as equally informative, but that is not the case for \Euclid spectra, where some pixels are flagged as problematic during the 1D extraction. We keep flagged pixels and spectra, since discarding them would bias the training distribution against faint targets, and instead weight each pixel so that the network favours the unflagged ones. The weight is supplied to the encoder as a second channel alongside the flux (Sect.\,\ref{sec:feature_eng}) and enters the reconstruction loss during both training and scoring. We define a pixel-wise weight $w_{ij}$ for the $j$-th pixel of the $i$-th spectrum,
\begin{equation}
  w_{ij} = w_{n_{\text{dither}},ij} \, w_{\text{mask},ij}\;.
  \label{eq:total_weight}
\end{equation}

The dither-based component $w_{n_{\text{dither}},ij}$ sets a binary threshold on the number of dithers,
\begin{equation}
  w_{n_{\text{dither}},ij} =
  \begin{cases}
    1 & \text{if } n_{\text{dither}} \geq 2\;, \\
    0 & \text{if } n_{\text{dither}} < 2\;.
  \end{cases}
  \label{eq:dither_weight}
\end{equation}
Pixels observed in fewer than two dithers receive zero weight in the loss, so that the model is not penalised when it ignores these unreliable pixels. The SIR combination flags the same pixels as \texttt{NOT\_USE} \citep{Q1-TP006}.

The mask-based component $w_{\text{mask},ij}$ encodes the pipeline quality flags. Let $M_{ijc} \in \{0, 1\}$ indicate whether the $c$-th \Euclid bitmask flag is set for pixel $j$ of spectrum $i$, and let $w_c$ be the weight of that flag (Table\,\ref{tab:mask_weights}). So that several flags on one pixel do not compound into an excessive penalty, a flagged pixel takes only the most severe (minimum) weight,
\begin{equation}
  w_{\text{mask},ij} =
  \begin{cases}
    \min \{ w_c : M_{ijc} > 0 \} & \text{if } \sum_c M_{ijc} > 0\;, \\
    1  & \text{otherwise.}
  \end{cases}
  \label{eq:mask_weight}
\end{equation}

\texttt{NOT\_USE} pixels receive $w_c = 0$, whereas pixels flagged as \texttt{EXT\_PBR}, assigned by SIR when dithered flux measurements are barely compatible with their formal uncertainties (\citealt{Q1-TP006}; Euclid Collaboration: Scodeggio et al., in prep.), are down-weighted to $w_c = 0.25$ rather than vetoed. On our confirmed-redshift sample (Sect.\,\ref{sec:validation_design}), we find empirically that \texttt{EXT\_PBR} is triggered more frequently on real emission lines than in the continuum: 36\% of pixels within two pixels of the expected H$\alpha$ wavelength carry the flag, compared with 30\% in the continuum, rising to 42\% for the strongest third of H$\alpha$ emitters. This probably reflects steeper flux gradients and small sub-pixel wavelength or dispersion-direction shifts between dithered exposures across bright, narrow lines. Setting $w_c = 0$ would therefore affect a large fraction of real emission-line signal. We exclude \texttt{EXT\_PBR} pixels only when estimating the continuum-level floor, scaling statistics, and stage-0 filters so that bright lines do not bias those statistics, while retaining them at weight $0.25$ in the reconstruction loss.

Pixels with \texttt{LOW\_SNR} keep full weight, $w_c = 1$, because this flag marks pixels where more than 30\% of the dither values were rejected in the combination, a coverage criterion already accounted for by the dither weight of Eq.\,(\ref{eq:dither_weight}; Euclid Collaboration: Scodeggio et al., in prep.). Finally, the other quality flags (\texttt{HIGH}, \texttt{LOW}, \texttt{REL\_FLUX}, \texttt{ABS\_FLUX}) receive a mild penalty, with $w_c = 0.75$.

\begin{table}[t]
  \centering
  \caption{Weights of the SIR bitmask flags in the loss. Flag names omit the prefix \texttt{MSK\_FLAG\_} of the SIR products; descriptions from the SIR combination step \citep{Q1-TP006}.}
  \label{tab:mask_weights}
  \begin{tabular}{@{}l c p{0.5\columnwidth}@{}}
    \hline\hline
    \noalign{\smallskip}
    Flag & $w_c$ & Description \\
    \hline
    \noalign{\smallskip}
    \texttt{NOT\_USE} & 0.0\phantom{0} & Not computable (e.g., fewer than two dithers) \\
    \texttt{LOW\_SNR} & 1.0\phantom{0} & More than 30\% of the dithers rejected \\
    \texttt{EXT\_PBR} & 0.25 & Dithers barely compatible with their errors \\
    \texttt{HIGH}   & 0.75 & A retained dither more than $3\sigma$ high \\
    \texttt{LOW}    & 0.75 & A retained dither more than $3\sigma$ low \\
    \texttt{REL\_FLUX} & 0.75 & Suspicious relative flux scaling \\
    \texttt{ABS\_FLUX} & 0.75 & Suspicious absolute flux scaling \\
    \hline
  \end{tabular}
\end{table}

\begin{figure}
  \centering
  \includegraphics[width=\linewidth]{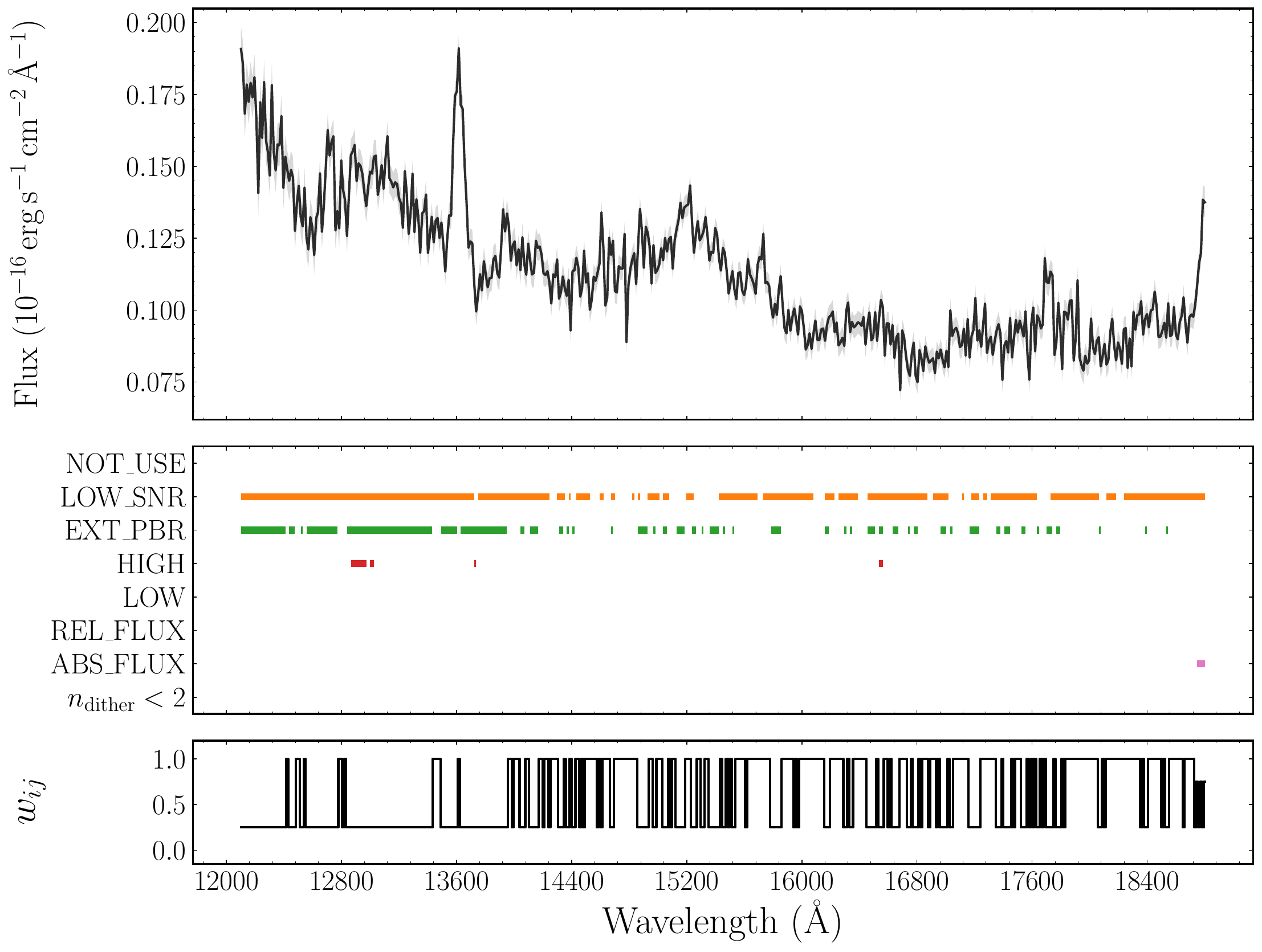}
  \caption{\emph{Top}: Example of an EDF-N spectrum in raw flux with its $1\sigma$ band. \emph{Middle}: Its seven pipeline bitmasks and the pixels covered by fewer than two dithers. \emph{Bottom}: The resulting pixel weight $w_{ij}$ as defined in Eq.\,(\ref{eq:total_weight}).}
  \label{fig:spectrum_bitmasks}
\end{figure}

Figure\,\ref{fig:spectrum_bitmasks} shows the \Euclid bitmasks and the resulting pixel weights for one spectrum, where the weight drops mainly on \texttt{EXT\_PBR} and the other flags, whereas \texttt{LOW\_SNR} pixels keep full weight. The weights of Table\,\ref{tab:mask_weights} are empirical and can be adjusted for future releases of the SIR pipeline.

The final objective function evaluates the reconstruction accuracy for a given spectrum $i$ as the weighted mean of the errors over all $D$ pixels (wavelengths). We use a weighted Huber loss \citep{huber1964} instead of a mean squared error, to be robust against unmasked cosmic rays and non-physical spikes in the continuum,
\begin{equation}
  \mathcal{L}_{\text{recon}, i} = \frac{\sum_{j=1}^{D} w_{ij} \mathcal{H}_\delta(x_{ij} - \hat{x}_{ij})}{\sum_{j=1}^{D} w_{ij}}\;,
  \label{eq:weighted_huber_final}
\end{equation}
where $x_{ij}$ is the preprocessed flux after the Gaussian smoothing, that is, the input of the model, and $\hat{x}_{ij}$ is the reconstructed flux. Normalising by the sum of the weights makes the score independent of the number of masked pixels, so that spectra with different levels of contamination are compared on the same scale. The Huber function $\mathcal{H}_\delta(a)$ uses a threshold of $\delta=5.0$, defined empirically and not optimised, with
\begin{equation}
  \mathcal{H}_\delta(a) = 
  \begin{cases}
    \frac{1}{2}a^2 & \text{if } |a| \le \delta\;, \\
    \delta \left(|a| - \frac{1}{2}\delta \right) & \text{otherwise.}
  \end{cases}
\end{equation}
During mini-batch training, the numerator and denominator are summed over all pixels in the batch.

\subsection{\label{sec:training}Training}
For both models, we drew \num{100000} spectra at random from EDF-N, of which \num{91943} pass stage 0. We then used $80\%$ of these for training and $20\%$ as a fixed validation set. We used the \texttt{AdamW} optimiser \citep{loshchilov2019} with a weight decay of $10^{-5}$, global gradient-norm clipping at $1.0$, and a batch size of 512. The initial learning rate is $2.83\times10^{-4}$ for the \texttt{DilatedVAE} and $8.49\times10^{-4}$ for the \texttt{HybridVAE}. These are the values set at a batch size of 64 ($10^{-4}$ and $3\times10^{-4}$), scaled by $\sqrt{8}$ for a batch size of 512. For both models, we use Kullback--Leibler (KL) annealing \citep{bowman2016}: the KL weight $\beta$ is held at zero for the first 10 epochs and then increased to $\beta_{\max} = 0.1$ over 20 epochs with a cosine schedule. After this ramp ends, the learning rate is halved whenever the smoothed median validation loss does not improve by at least $10^{-4}$ for 10 consecutive epochs, down to a floor of $10^{-7}$. The KL term is normalised per pixel so that it is on the same scale as the reconstruction loss. Early stopping, best-checkpoint selection, and learning-rate reduction remain inactive during this 30-epoch ramp; afterwards, training stops when the exponentially smoothed (exponential moving average factor $0.3$) median per-spectrum spectral validation loss has not improved for 20 epochs, up to a maximum of 300 epochs.

We fixed the training settings on a development set of \num{20000} randomly drawn EDF-N spectra, with two seeds per setting. A batch size of 512 gives the same sensitivity to injected anomalies (Sect.\,\ref{sec:validation_design}) as a batch size of 64 in less time (1.8\,h against 2.3\,h on the \num{20000}-spectrum development set for the five candidate models of Appendix\,\ref{app:model_selection}). The training-set size was chosen from the learning curve of Fig.\,\ref{fig:learning_curve}. Increasing the training size from \num{20000} to \num{400000} spectra changed the sensitivity to injected science-like anomalies (measured on a 0.5--1 scale; Sect.\,\ref{sec:validation_design}) by less than $0.04$ (0.83--0.86), while the sensitivity to technical anomalies decreased slightly, from 0.54 to 0.50. We therefore adopted \num{100000} spectra, which reaches the highest reproducibility of the curve at a lower computing cost than the larger sizes. Training the two final models on one GPU takes about 3\,h (1.3\,h for the \texttt{DilatedVAE} and 1.6\,h for the \texttt{HybridVAE}).

\section{\label{sec:anomaly_scoring}Anomaly scoring metrics}

Each latent space and the reconstructed output of each model are transformed into anomaly scores. Because anomalies can be due to large flux residuals or isolated positions in the latent space, we compute four scores for every model: the weighted reconstruction error, that is, the loss $\mathcal{L}_{\text{recon}, i}$ of Eq.\,(\ref{eq:weighted_huber_final}) evaluated for each spectrum with the trained model; the $k$-nearest-neighbour \citep[$k$NN;][]{knn} distance; the local outlier factor \citep[LOF;][]{LOF}; and the Isolation Forest score \citep{isolation_forest}. For the multi-modal model, we add the reconstruction error of the photometry. We group these scores into three views: a spectrum view, with the spectral reconstruction error; a latent view, with the three latent-space scores; and a photometric view, with the photometric reconstruction error.

\subsection{\label{sec:latent_choice}Latent-space scores}

The three latent-space scores measure how isolated the latent mean $\mu_\phi$ of a spectrum is relative to the training sample (Sect.\,\ref{sec:training}). All three detectors are fitted on the latent means of the training spectra so that every spectrum is evaluated against the same reference; spectra outside the training sample are scored as new points, and for $k$NN and LOF a training spectrum is never counted as its own neighbour. First, the $k$NN distance measures global isolation as the Euclidean distance $d_k(\mu_\phi)$ to the $k$-th nearest training latent mean, averaged over three neighbourhood scales,
\begin{equation}
  S_{k{\rm NN}}(\mu_\phi) = \frac{1}{3} \sum_{k \in \{20,\,50,\,100\}} d_k(\mu_\phi)\;.
\end{equation}
Second, the LOF measures local isolation by comparing the local reachability density [$\mathrm{lrd}$, the inverse of the mean reachability distance to the $k$ nearest neighbours $N_k(\mu_\phi)$] of $\mu_\phi$ with that of its neighbours,
\begin{equation}
  S_{\rm LOF}(\mu_\phi) = \frac{\sum_{o \in N_k(\mu_\phi)} \frac{\mathrm{lrd}(o)}{\mathrm{lrd}(\mu_\phi)}}{|N_k(\mu_\phi)|}\;,
\end{equation}
averaged over the same three scales ($k = 20, 50, 100$) to handle density variations across clusters. Values near unity indicate a density similar to the surrounding neighbourhood, whereas larger values indicate local isolation. In comparative benchmarks, $k$NN and LOF rank among the strongest unsupervised outlier detectors \citep{campos2016evaluation}.

Third, the Isolation Forest measures how quickly random recursive partitions isolate a point, since outliers require fewer splits than points in dense clusters
\begin{equation}
  S_{\rm IF}(\mu_\phi, n) = 2^{-E[h(\mu_\phi)]/c(n)}\;,
\end{equation}
where $E[h(\mu_\phi)]$ is the mean path length (number of splits to isolate $\mu_\phi$) across an ensemble of 300 trees, each grown on a random subsample of $n = 8192$ training spectra, and $c(n)$ normalises by the expected path length of an unsuccessful search in a binary tree of $n$ points so that shorter paths give higher scores. We adopted this trio after comparing eight latent-space scores on the development set (Appendix\,\ref{app:latent_scores}).

\subsection{\label{sec:photo_recon}Photometric reconstruction error}

For the multi-modal model, the photometric branch reconstructs the normalised aperture fluxes. Its reconstruction error, $S_{\rm photo}$, measures how well the photometry of a source agrees with what the model expects from the joint distribution of spectra and photometry. It is the only score sensitive to inconsistencies between the spectrum and the photometry of a source (e.g., a mismatched counterpart or a contaminated spectrum). We use the mean Huber loss ($\delta = 1$) over the observed bands of the source, computed on the scaled fluxes that the model uses, and missing bands enter neither the training loss nor the score.

\subsection{\label{sec:local}Local residual alarm}

The reconstruction error is a weighted mean over the pixels with non-zero weight. As a result, a feature a few pixels wide, such as a cosmic-ray residual, an isolated spike, or a single strong emission line, competes with the noise of about 500 pixels. In addition, we search the residual for its strongest local feature, as done in searches for narrow features in the residual of a learned continuum \citep{2020AJ....160...45P,2023MNRAS.526.3744S}. We compute the residual $r_j = x_j - \hat{x}_j$, where $x_j$ is the preprocessed flux before smoothing, so that narrow features are not attenuated. We normalise the residual by the pixel noise of the spectrum, $\sigma = 1.4826\,\mathrm{MAD}(x_j - x_{j-1})/\sqrt{2}$, computed from the first differences between adjacent usable pixels. The first differences remove the continuum, the factor 1.4826 scales the MAD to the standard deviation of Gaussian noise, the MAD is insensitive to emission lines and spikes, and the division by $\sqrt{2}$ gives the pixel noise for uncorrelated noise. We then slide box windows of $n = 1$, $3$, $7$, and $15$ pixels along the residual, keeping only those in which every pixel has a non-zero weight (Eq.\,\ref{eq:total_weight}), that is, \texttt{NOT\_USE} unset and at least two dithers. Dividing the sum of a window by $\sqrt{n}$ gives it unit standard deviation for uncorrelated noise, so that windows of different widths can be compared,
\begin{equation}
  S_{\rm loc} = \max_{n,\,j}\left|\frac{1}{\sqrt{n}}\sum_{k \in W_n(j)} \frac{r_k}{\sigma}\right|\;,
\end{equation}
where $W_n(j)$ is the window of $n$ pixels centred on pixel $j$, $r_k$ is the residual of pixel $k$, and the maximum is taken over all window widths and positions. The sign, centre, and width of the strongest window are stored with the score, so one can see where the feature is and whether it is an excess or a deficit. Because the residual is measured in units of the noise of the spectrum itself, re-noising a spectrum does not raise $S_{\rm loc}$.  

\begin{figure}
  \centering
  \includegraphics[width=\columnwidth]{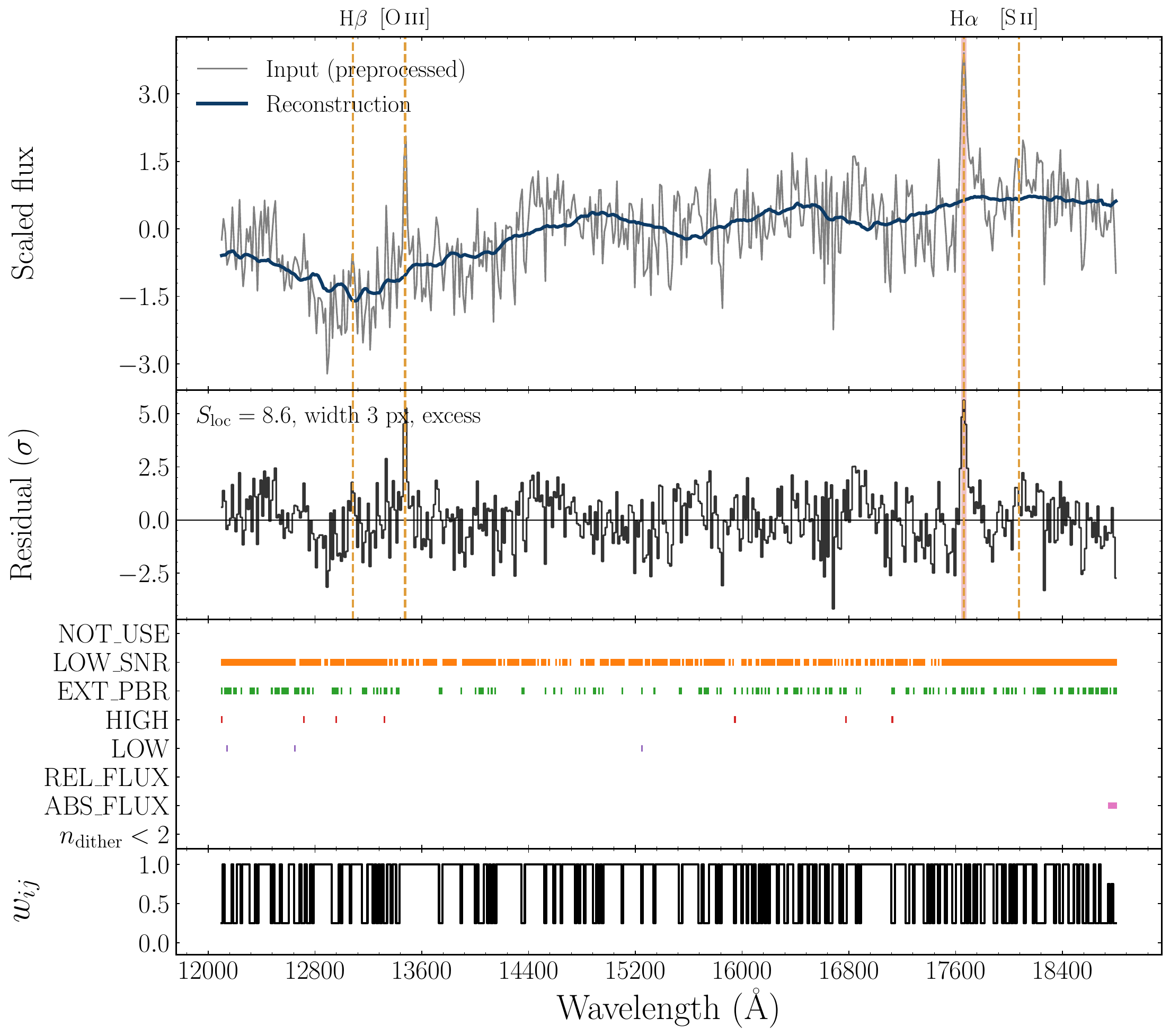}
  \caption{Local residual of an EDF-N galaxy with a confirmed redshift, Euclid\,DR1\,J181602.508+643558.34, at $z = 1.69$, with a consensus percentile of 0.77 and no alarm. \emph{Top}: Preprocessed input before smoothing (grey) and \texttt{DilatedVAE} reconstruction (blue). \emph{Second panel}: Residual in units of the pixel noise $\sigma$. \emph{Third panel}: Pipeline bitmasks and pixels covered by fewer than two dithers. \emph{Bottom}: Pixel weight $w_{ij}$ of Eq.\,(\ref{eq:total_weight}). The shaded band marks the strongest window ($S_{\rm loc} = 8.6$, three pixels, excess). Dashed lines mark the expected emission lines at the redshift from the SPE spectroscopic-redshift processing function \citep{DR1-TP025}. The spectrum was drawn at random among the spectra whose redshift every inspector judged certain and that are selected by the balanced emission-line selection of Sect.\,\ref{sec:recipe_lines}.}
  \label{fig:local_example}
\end{figure}

Figure\,\ref{fig:local_example} shows the residual of a galaxy with a confirmed redshift. The reconstruction follows the continuum but not the emission lines, and the strongest window lies on H$\alpha$. Three of the five pixels of H$\alpha$, including its peak, carry the \texttt{EXT\_PBR} flag and enter the loss with a weight of 0.25.

Although adding $S_{\rm loc}$ to the consensus raised injection sensitivity and lowered noise alarms on the development set, we keep it out of the consensus because it flags ordinary emission-line galaxies and inflates the confirmed-redshift flag rate (Sect.\,\ref{sec:complementarity}). On its own, $S_{\rm loc}$ recovers 96\% of injected spikes and extreme emission lines in its top 5\%, but only 21\% of continuum breaks and 10\% of broad lines. It therefore complements rather than replaces the global scores, so we report it as a separate fourth alarm (Sect.\,\ref{sec:consensus}), evaluated on real spectra in Sect.\,\ref{sec:visual} and used for emission-line selections in Sect.\,\ref{sec:recipes}.

\subsection{\label{sec:views}From scores to views}

To place all scores on a common scale without letting noisy spectra dominate the upper tail, we convert each score $s$ of model $m$ into a percentile rank $\mathrm{pr}_{m,s} \in [0,1]$ within deciles of raw spectral S/N, so that every S/N decile contributes about equally to the top ranks. Here, the S/N of a spectrum is defined before trimming or scaling as the median, over the pixels with a finite flux, a positive variance, and \texttt{NOT\_USE} unset (regardless of \texttt{EXT\_PBR}), of the ratio of the raw flux to the square root of its variance.

We average the ranks into three views, which group the scores by the kind of anomaly they measure:
\begin{itemize}
  \item spectrum view: the weighted mean over models of the spectral reconstruction rank;
  \item latent view: the weighted mean over models of the mean rank of the three latent-space scores of each model (LOF, $k$NN distance, Isolation Forest);
  \item photometric view: the rank of $S_{\rm photo}$, only in the multi-modal model.
\end{itemize}

In combining the two models within the spectrum and latent views (and in the local residual alarm below), we weight the \texttt{DilatedVAE} by $2/3$ and the \texttt{HybridVAE} by $1/3$. This gives the spectrum-only model twice the weight, reflecting its higher reproducibility between trainings and lower false-alarm rate on confirmed-redshift spectra, matching the stability of an ensemble with two independent \texttt{DilatedVAE} trainings at lower cost (Appendix\,\ref{app:model_selection}). If a score is undefined for a given source, the weights are renormalised over the available scores. Since averaging ranks compresses the distribution away from 0 and 1, we re-rank each combined view into a percentile before reporting it. Unlike the views and the local residual alarm, the consensus score introduced next combines all individual scores with equal weight.

\subsection{\label{sec:consensus}Consensus score}

A simple average of percentile ranks treats all rank increments equally, so an extreme anomaly in one score can be diluted by typical values in the others. To give greater weight to extreme upper tails, we combine all individual scores of both models using Fisher's method \citep{fisher1925}. For each score $s$ of model $m$, we convert its S/N-stratified percentile rank $\mathrm{pr}_{m,s}$ into an upper-tail fraction, $p_{m,s} = 1 - \mathrm{pr}_{m,s} + 1/(n+1)$, which decreases towards zero for the most anomalous objects; here $n$ is the number of scored spectra in the catalogue, and the $1/(n+1)$ offset keeps $p_{m,s}$ strictly positive so its logarithm is finite. We then define the consensus score as the mean of $-2\ln p_{m,s}$ over the $K$ available scores of the object,
\begin{equation}
  S_{\rm cons} = \frac{1}{K} \sum_{m} \sum_{s} \left(-2 \ln p_{m,s} \right)\;,
  \label{eq:consensus}
\end{equation}
where $K = 9$ (the spectral reconstruction error and three latent-space scores of each model, plus the photometric reconstruction error of \texttt{HybridVAE}), or $K = 8$ when photometry is missing. Every score counts once, so the latent-space scores make up six of the nine terms. Because $-2\ln p_{m,s}$ stays small for typical spectra ($p_{m,s} \sim 0.5$) but grows rapidly in the upper tail ($p_{m,s} \ll 1$), an object that is strongly anomalous in a few scores ranks above one that is only mildly elevated across all of them. Averaging over $K$ rather than summing keeps sources without photometry ($K = 8$) on the same scale as the rest of the catalogue. Since the individual scores are correlated, $S_{\rm cons}$ does not follow a $\chi^2$ distribution and is not a calibrated probability; we use it only to order the catalogue.

We convert $S_{\rm cons}$ into a percentile, $p_{\rm cons}$, because the value of $S_{\rm cons}$ depends on the correlations between the scores and has no direct interpretation. The percentile gives the fraction of our catalogue below the object, so that one can select a fixed fraction of the sample, as for the views.

Although $-2\ln p$ emphasises extreme tails more strongly than a rank average, agreement across all nine terms still dominates, diluting anomalies visible in only one view (Sect.\,\ref{sec:complementarity}). The catalogue therefore also reports \texttt{view\_alarm}, listing every view in which a source lies in the top 5\% by default. This column includes \texttt{local} when $S_{\rm loc}$ (ranked within S/N deciles and combined over the two models with the weights of the views) lies in its own top 5\%. Section\,\ref{sec:local} explains why $S_{\rm loc}$ is not part of the consensus.

\section{\label{sec:validation_design}Validation design}
Validating an unsupervised method requires references that are independent of the method itself, and we use the following five.
\begin{enumerate}
  \item Injected anomalies: We copy one hundred spectra of the development set once per anomaly class and amplitude, across eight spectral classes (extreme and broad emission lines, isolated spikes, continuum breaks, oscillations, over-subtractions, plateaus, and masked blocks) and four photometric classes (swaps, colour tilts, band shifts, and a brightness-only control), each injected at three strengths (Fig.\,\ref{fig:recall_per_class}, Appendix\,\ref{app:injections}, and Table\,\ref{tab:injections}). For each class, the sensitivity of a score measures how often an injection moves the score more than fresh noise does, which makes it an area under the receiver operating characteristic curve (AUC),
  \begin{equation}
    s = P(\Delta_{\rm inj} > \Delta_{\rm noise})\;,
    \label{eq:sensitivity}
  \end{equation}
  where $\Delta_{\rm inj}$ is the change of the score of an injected spectrum with respect to its base spectrum, $\Delta_{\rm noise}$ is its change caused by re-noising alone, and $P$ is the fraction of all pairs of injected and re-noised spectra in which $\Delta_{\rm inj}$ exceeds $\Delta_{\rm noise}$. It equals $0.5$ when the injection moves the score no more than fresh noise does, and $1$ when every injection moves it more. We evaluate $s$ on the medium and strong injections across both emission-line classes together ($s_{\rm sci}$) and across the six other spectral classes together ($s_{\rm tech}$).
  \item Pure-noise null: We copy each development spectrum with Gaussian noise of standard deviation equal to its own pixel noise $\sigma$ (Sect.\,\ref{sec:local}), with masks, dithers, and photometry unchanged. Nothing real changes between the two copies, so the noise-alarm rate is the fraction of development spectra that enter the top 5\% only after re-noising.
  \item Reproducibility: We measure it as the fraction of the top 5\% of one ensemble that is also in the top 5\% of a second ensemble trained with different random seeds.
  \item Visual inspection: A sample of 967 EDF-N spectra, drawn with recorded inclusion probabilities that favour the top of the catalogue and of each view, was inspected blind in raw flux and labelled Clean, Atypical, Technical, or Unsure, with sub-labels such as clear emission lines or isolated spikes. Visual inspection is the usual reference for the quality of survey spectra \citep[e.g.,][]{2023AJ....165..124A,2023ApJ...943...68L,DR1-TP025}. Twenty spectra shown twice received the same label in 80\% of the cases. We weight each of the 953 spectra not labelled Unsure by the inverse of its inclusion probability \citep[Horvitz--Thompson weighting;][]{horvitz1952}, correcting for the oversampling of the top ranks so that shares and AUCs represent the full catalogue. A subset of 1710 spectra from the SPE redshift-validation campaign was inspected in the same way, with 1465 labelled Clean.
    \item Spectra with a confirmed redshift: In the SPE redshift-validation campaign, inspectors graded 4000 EDF-N spectra \citep{DR1-TP025}. To measure false alarms on usable science spectra and test emission-line recovery (Sect.\,\ref{sec:recipes}), we need spectra with confirmed emission lines rather than purely continuum redshifts, since blind inspection can mistake a faint real line for a defect. We therefore keep the 2590 spectra with rounded grade 3 or 4 (2567 after stage 0: 712 grade 4 and 1855 grade 3). Because our ranking targets technical defects first (Sect.\,\ref{sc:Intro}), flagging these usable emission-line spectra counts as a false alarm here; users seeking strong emitters can select them via the spectrum view or Sect.\,\ref{sec:recipes}.
\end{enumerate}

Two further sets test the full pipeline on real spectra: defects injected into the raw flux of visually Clean spectra, before stage 0; and photometric injections into the 2457 confirmed-redshift spectra with at least seven of the nine bands observed. We compare all scores at the same alarm budget $b$ (0.01 or 0.05), with the threshold of each score at its own $(1-b)$ quantile on the uninjected spectra, so that no score gains recall only by flagging more spectra. The recall of a class is the fraction of its injected spectra above this threshold. The purities quoted in Sect.\,\ref{sec:recipes} and Table\,\ref{tab:recipes} carry 95\% percentile intervals from 2000 bootstrap resamples \citep{efron1979} of the inspected spectra, each resample keeping their Horvitz--Thompson weights. Since all scores are evaluated on the same spectra, we compare them on paired samples, and the interval of a difference between two scores comes from a paired bootstrap of these spectra (Appendix\,\ref{app:preproc_tests}).

\section{\label{sec:Results}Performance of the ranking}

\subsection{\label{sec:complementarity}Consensus score versus individual scores}
\begin{figure}[ht]
  \centering
  \includegraphics[width=0.95\columnwidth]{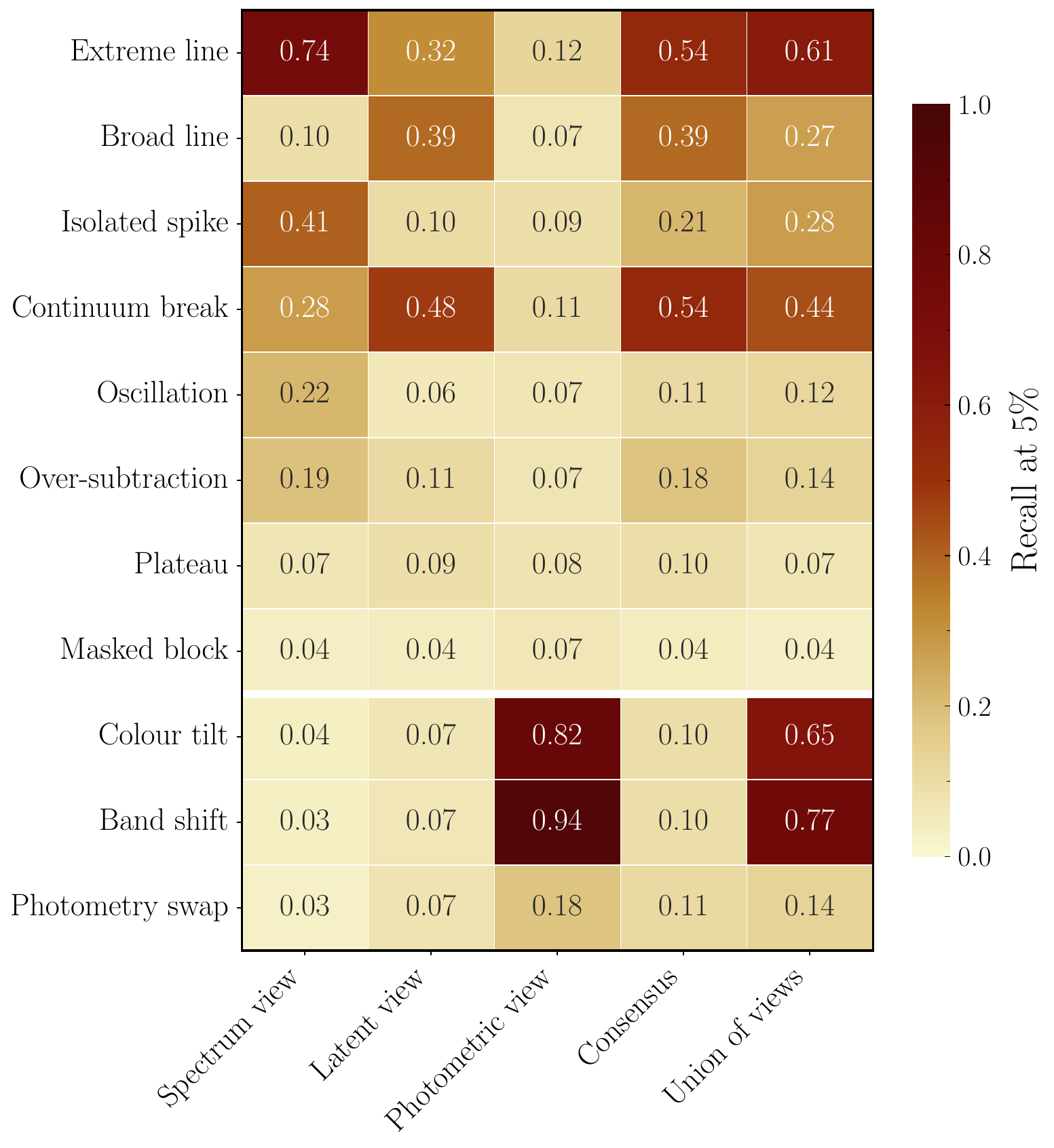}
  \caption{Recall at a 5\% budget per injected class, for each view, the consensus, and the union of the views, for the medium and strong injections of the development set, averaged over two trainings. Spectral classes are above the white line and photometric classes below it.}
  \label{fig:recall_per_class}
\end{figure}

Figure\,\ref{fig:recall_per_class} and Table\,\ref{tab:performance} compare the 5\% recall across injected classes. Combining scores into a consensus dilutes anomalies detected by only one view. Compared with the spectrum view, the consensus recovers fewer extreme emission lines, spikes, and oscillations, and compared with the photometric view, it misses most photometric mismatches because the photometric error is only one of its nine terms. All scores detect flat plateaus and masked blocks poorly (recall of 15\% or less). The same pattern holds at a 1\% budget and when photometric anomalies are injected into the 2457 confirmed-redshift spectra (75\% and 96\% recall for the photometric view, versus 12--13\% for the consensus). Photometry swaps are recovered in only 18\% of cases, because the replaced photometry still matches that of a typical real source. Table\,\ref{tab:performance} summarises all validation measures of Sect.\,\ref{sec:validation_design} for our two models, the three views, their union, and the consensus, which we discuss in the remainder of this section.

\begin{table*}[t]
  \caption{Performance of our two models, the three views, the union of the views, and the consensus. Development set (Sect.\,\ref{sec:validation_design}): sensitivity to science-like and technical injections, $s_{\rm sci}$ and $s_{\rm tech}$; false alarms from noise; agreement of the top 5\% between two trainings; and recall at a 5\% budget of the injected extreme emission lines, colour tilts, and band shifts. Real EDF-N spectra: AUC against the visual labels (technical against the rest), and share of the confirmed-redshift spectra in the top 5\%.}
  \label{tab:performance}
  \centering
  \begin{tabular}{lccccccccc}
    \hline\hline
    \noalign{\smallskip}
    & \multicolumn{7}{c}{Development set} & \multicolumn{2}{c}{Real spectra} \\
    Ranking & $s_{\rm sci}$ & $s_{\rm tech}$ & Noise & Agreement & Extreme & Colour & Band & AUC & Confirmed \\
     & & & alarms (\%) & (\%) & lines (\%) & tilts (\%) & shifts (\%) & & $z$ (\%) \\
    \hline
    \noalign{\smallskip}
    \texttt{DilatedVAE} & 0.830 & 0.575 & 4.3 & 83.2 & 38.2 & 4.5 & 4.5 & 0.752 & 4.7 \\
    \texttt{HybridVAE} & 0.882 & 0.494 & 3.4 & 76.5 & 45.5 & 9.5 & 8.7 & 0.738 & 9.9 \\
    Spectrum view & 0.470 & 0.361 & 14.3 & 75.6 & 74.0 & 3.5 & 3.3 & 0.676 & 11.1 \\
    Latent view & 0.885 & 0.594 & 1.4 & 88.6 & 31.5 & 6.8 & 6.5 & 0.759 & 4.4 \\
    Photometric view & 0.572 & 0.511 & 1.2 & 65.8 & 12.5 & 82.0 & 93.8 & 0.565 & 12.1 \\
    Union of the views & 0.649 & 0.463 & 6.3 & 76.6 & 61.0 & 64.5 & 77.2 & 0.706 & 8.5 \\
    Consensus & 0.903 & 0.527 & 3.8 & 87.6 & 53.8 & 9.8 & 9.8 & 0.751 & 6.5 \\
    \hline
  \end{tabular}
\end{table*}

The spectrum and photometric views are less stable than the consensus (Table\,\ref{tab:performance}), and the spectrum view produces almost four times as many noise alarms. The union of the views recovers single-view classes at the cost of lower reproducibility and weaker visual-label agreement. Including the local residual directly, either inside the consensus or in the union of views, raises the share of confirmed-redshift spectra in the top 5\% to 10.9\% and 28.0\%, respectively. Since no single ranking dominates every metric, the catalogue orders spectra by the consensus while reporting separate view percentiles and alarms to recover diluted classes (Sects.\,\ref{sec:consensus} and \ref{sec:physical_validation}).

The latent view alone, which contributes six of the nine Fisher terms, matches or outperforms the consensus on every metric in Table\,\ref{tab:performance} except science-like and photometric injections. The consensus is thus a compromise across views, trading single-view sensitivity for a single ordering of all views.

\subsection{\label{sec:ensemble_value}Value of our ensemble}
Combining the two architectures improves both reproducibility and coverage (Table\,\ref{tab:performance}). The ensemble achieves higher top-5\% agreement between trainings than either model alone (87.6\% against 83.2\% for the \texttt{DilatedVAE} on the development set, with binomial standard errors of about 1.1 percentage points), higher sensitivity to science-like anomalies, and stronger recovery of extreme emission lines. On technical sensitivity, noise alarms, and confirmed-redshift flag rate, it sits between the two models while matching the visual-label AUC of the \texttt{DilatedVAE}. Only the \texttt{HybridVAE} supplies the photometric view; without it, photometric mismatch recall falls to the 5\% chance rate expected at a 5\% budget.

\subsection{\label{sec:orthogonality}Agreement between models}
The two models rank the catalogue similarly, with a Spearman rank correlation \citep{spearman1904}, which depends only on the order of the spectra, of $\rho = 0.82$ between their scores on the entire catalogue. The consensus follows the latent view ($\rho = 0.93$), whose scores are six of its nine terms, and correlates less with the spectrum view ($\rho = 0.75$) and the photometric view ($\rho = 0.32$). The spectrum view correlates less with the latent view ($\rho = 0.60$), and the photometric view is almost independent of the others ($\rho \leq 0.33$). Thus, the models are correlated but not redundant. Low correlation alone, however, does not imply complementary sensitivity \citep{kuncheva2003measures}, which Sect.\,\ref{sec:complementarity} measures directly.

\subsection{\label{sec:visual}Visual labels and confirmed redshifts of real spectra}
In the visually inspected sample from Sect.\,\ref{sec:validation_design}, 953 EDF-N spectra received a label other than Unsure. After correcting for the non-uniform sampling probabilities using the Horvitz--Thompson weights of Sect.\,\ref{sec:validation_design}, 24.9\% of our catalogue shows a visible technical defect. The consensus separates these spectra with technical defects (hereafter technical spectra) from the rest with an AUC of 0.751, and 72\% of its top 5\% show a technical defect. The latent view performs as well, while the spectrum and photometric views agree less with the labels (Table\,\ref{tab:performance}). Without ranking within S/N deciles, the AUC of the consensus falls to 0.612, and 97\% of its top 5\% lies in the faintest third of our catalogue.

The local residual alarm flags 52\% of the 44 spectra with clear emission lines, versus 10\% for the top 5\% of the consensus. Of the local alarms, 37\% are ordinary emission-line galaxies. Every alarmed spectrum with clear emission lines shows an excess at least three pixels wide, while 95\% of the alarmed isolated spikes are a single pixel wide; requiring an excess of at least three pixels therefore recovers all alarmed clear emission-line spectra with a purity of 67\% (rising to 81.0\% when uncertain emission lines are also included; Sect.\,\ref{sec:recipe_lines}).

A Clean label only means that no major defect is visible, and it does not show that a spectrum is usable for science. We therefore also measure the false alarms on the confirmed-redshift sample of Sect.\,\ref{sec:validation_design}. Of its 2567 spectra that pass stage 0, the consensus places 6.5\% in its top 5\%, and its spectral part 5.5\%. Because the SPE visualisation-campaign grade assesses the measured redshift quality rather than the absence of technical issues (20 confirmed-redshift spectra were labelled Technical in our blind inspection), this 6.5\% rate is an upper limit on the true false-alarm rate.

Finally, defects injected into the raw flux of visually Clean spectra test the entire pipeline, including stage 0 (Appendix\,\ref{app:injections}). At a 5\% budget (including stage-0 rejections), 7.5$\sigma$ over-subtractions, offset plateaus (blocks shifted by $\pm 7.5\sigma$, unlike the unshifted flat plateaus of the development set; Table\,\ref{tab:injections}), oscillations, and spiky noise are all recovered (100\%), whereas at $1.5\sigma$ only over-subtractions (78\%) and oscillations (68\%) are frequently detected. Thus, strong defects of these shapes are caught, but the frequency with which real defects reach such amplitudes is measured with the visual labels.

\section{\label{sec:content}Content of the EDF-N catalogue}
In this section, we describe what the catalogue contains: how its ranking and alarms relate to depth and to the photometric catalogue (Sect.\,\ref{sec:physical_validation}); which types of source populate the top of the rankings (Sect.\,\ref{sec:composition}); how reliable these types are by eye (Sect.\,\ref{sec:classification}); what the photometric view adds (Sect.\,\ref{sec:photo_view}); and how to select spectra for a given use (Sect.\,\ref{sec:recipes}). Individual examples from the top of the views are shown in Appendix\,\ref{app:examples}.

\subsection{\label{sec:physical_validation}Structure of our catalogue}

\begin{figure*}[!t]
  \centering
  \includegraphics[width=0.9\linewidth]{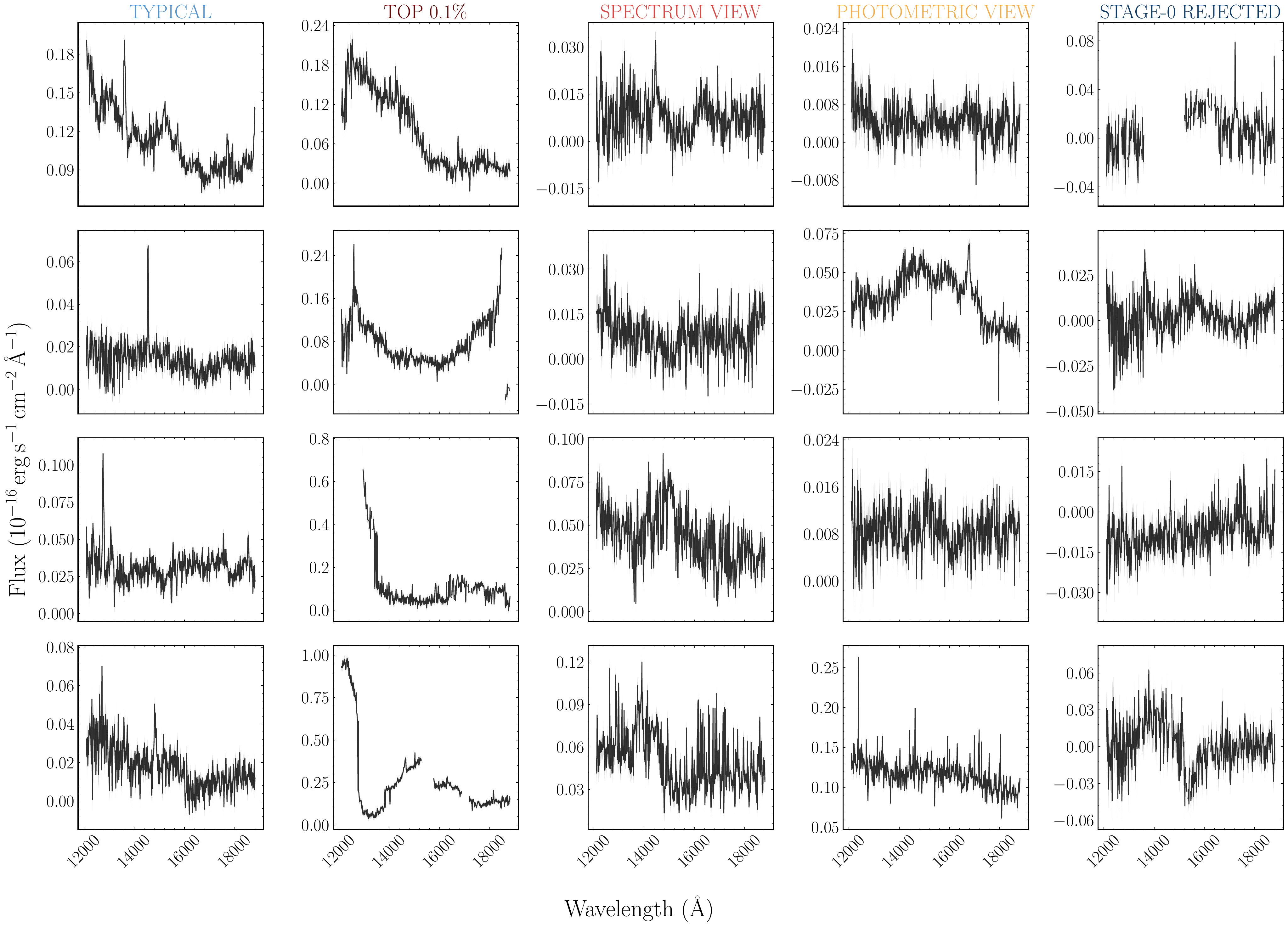}
  \caption{Spectra of the EDF-N catalogue in raw flux, with the $1\sigma$ band, drawn at random within five groups: typical spectra, here emission-line galaxies labelled by eye in the visually inspected sample, outside the top 5\% of the consensus and without alarms; the top 0.1\% of the consensus; spectra with only the spectrum-view alarm and only the photometric-view alarm, outside the top 5\% of the consensus; and spectra rejected by stage 0 (Sect.\,\ref{sec:feature_eng}). In this draw, the top of the consensus shows continuum breaks, partial wavelength coverage, and steep continua. The spectra with only a photometric alarm look ordinary, since the mismatch is in the photometry.}
  \label{fig:spectral_examples}
\end{figure*}

The visual labels of Sect.\,\ref{sec:visual} show that technical defects, rather than unusual astrophysical sources, dominate the top of the ranking (Fig.\,\ref{fig:spectral_examples}). This makes the catalogue useful for quality control, and is the reason why it is a ranking with an alarm for each view, rather than a list of high-confidence anomalies.

Ranking detectors within S/N deciles keeps the consensus top-5\% share nearly uniform across deciles (4.4--5.8\%). The photometric view is a single within-decile score (5\% per decile) and the spectrum view stays close to 5\%, whereas the latent view combines six ranks across both models and drops from 6.9\% in the second decile to 2.5\% in the highest. Dependence on observing depth nevertheless persists: the consensus top-5\% rate falls monotonically with median dither count, from 19.8\% for fewer than four dithers to 1.6\% for 24 or more (and similarly from 10--18\% to 1--3\% across individual views). Spectra built from fewer dithers have weaker outlier rejection during SIR combination (Euclid Collaboration: Scodeggio et al., in prep.), allowing single-exposure artefacts to survive.

Table\,\ref{tab:alarm_overlap} summarises how the consensus top 5\% relates to the individual view alarms. Nearly every spectrum in the top 5\% of the consensus (96.1\%) triggers at least one view alarm, and more than half trigger two or three, showing that the views agree on most of the spectra at the top of the consensus. The converse does not hold: most photometric-view and local-residual alarms lie outside the consensus top 5\%, and 7.0\% of the catalogue carries a view alarm without entering the consensus top 5\%. This asymmetry is expected when combining complementary views and shows why the catalogue provides separate view alarms alongside the consensus ranking.

\begin{table}[t]
  \centering
  \footnotesize
  \caption{Overlap between the consensus top 5\% and the individual 5\% alarms across the EDF-N catalogue.}
  \label{tab:alarm_overlap}
  \begin{tabular}{@{}lr@{}}
    \hline\hline
    \noalign{\smallskip}
    Subset & Share (\%) \\
    \hline
    \noalign{\smallskip}
    \multicolumn{2}{@{}l}{\textit{Inside the consensus top 5\%}} \\
    At least one view alarm\tablefootmark{a} & 96.1 \\
    \noalign{\smallskip}
    \multicolumn{2}{@{}l}{\textit{View alarms falling in the consensus top 5\%}} \\
    Spectrum-view alarms & 59\phantom{.0} \\
    Latent-view alarms & 77\phantom{.0} \\
    Photometric-view alarms & 20\phantom{.0} \\
    Local residual alarms & 26\phantom{.0} \\
    \noalign{\smallskip}
    \multicolumn{2}{@{}l}{\textit{Full catalogue}} \\
    At least one view alarm & 11.7 \\
    View alarm outside consensus top 5\% & 7.0 \\
    At least one alarm (incl.\ local residual) & 14.7 \\
    \hline
  \end{tabular}
  \tablefoot{\tablefoottext{a}{In the top 5\%, 43\%, 45\%, and 8\% of the spectra carry one, two, and three view alarms, respectively.}}
\end{table}

Finally, to test whether the ranking can be predicted from the photometric catalogue, we computed the predictive power score \citep[PPS;][]{pps} for the consensus and each view percentile on \num{20000} randomly selected spectra. The PPS measures, on a 0--1 scale, how much a cross-validated decision tree using a single feature reduces the prediction error relative to a naive baseline that always predicts the sample median (0 means no improvement over the median; 1 means exact prediction), while being able to capture nonlinear relations. We evaluated all 190 numerical columns of the MER catalogue, covering fluxes, colours, flags, and identifiers, together with the pipeline quantities, such as S/N and number of dithers. No feature reaches a PPS of 0.05 for any percentile. For the consensus and the spectrum and latent views, the highest PPS comes from the median number of dithers (0.016--0.024), consistent with the dependence on observing depth found above. For the photometric view, the highest PPS comes from the MER spurious-source probability (PPS$= 0.032$). The HSC band flags all have a PPS below 0.01, and S/N carries no predictive power by construction, since we compute the ranks within S/N deciles.

\subsection{\label{sec:composition}Composition by source type}
To examine which sources populate the top of the rankings, we drew random samples of \num{20000} spectra from four disjoint bands of the consensus percentile: the top 0--1\%; 1--3\%; 3--5\%; and 5--10\%. We also drew samples of 5000 spectra from the same bands of each view, and a random sample of \num{39853} spectra from our whole catalogue. For each source, we retrieved from the \Euclid archive the MER catalogue quantities \citep{DR1-TP009}, the SPE classification, redshifts, and line measurements \citep{DR1-TP025}, and the photometric redshifts and class probabilities from the PHZ processing function \citep{DR1-TP011}, and we matched the sample to \textit{Gaia} DR3 \citep{2016A&A...595A...1G, 2023A&A...674A...1G}. Each source receives one type -- the first of the following that applies.
\begin{enumerate}
  \item Star: a source matching any of the following criteria:
  \begin{enumerate}
    \item a \textit{Gaia} star, defined as a \textit{Gaia} DR3 source within \ang{;;1} after moving \textit{Gaia} positions to the \Euclid epoch with proper motions, whose parallax or proper motion exceeds five times its error;
    \item the SPE class STAR;
    \item a PHZ star probability above 0.5 with a MER point-like probability of at least 0.5.
  \end{enumerate}
  \item Bright-star mask: a source inside the VIS or NIR bright-star mask of MER.
  \item VIS drop-out: a source with no VIS detection, or with VIS S/N below 3, while \YE, \JE, and \HE\ are detected with S/N $\geq 5$.
  \item QSO: a source with the SPE class QSO.
  \item Galaxy with a reliable redshift: a source with an SPE galaxy solution that passes the reliability criteria of \citet{DR1-TP025}.
  \item Galaxy with another redshift: a source with an SPE galaxy solution that fails those criteria.
  \item No galaxy redshift: a source for which SPE gives no galaxy solution.
\end{enumerate}

We fixed these definitions before computing the tables, except for the positional match to \textit{Gaia}, adopted later to use the same stars as Sect.\,\ref{sec:photo_view}, which changed the percentage of stars by less than 0.2 percentage points. The enrichment of a type in a band is its share in that band divided by its share in the random sample of our catalogue. An enrichment of 1.0 means that the ranking does not preferentially select the type, and a value larger than 1.0 means that it concentrates the type in that band. Note that a rare type can have a high enrichment and still represent only a small share of the band. We test each enrichment against one with a Fisher exact test \citep{fisher1935}, suited to the small counts of the rare types, and call significant those with a false-discovery-rate-adjusted $q < 0.01$ using the Benjamini--Hochberg multiple-testing correction \citep{benjamini1995}.

Table\,\ref{tab:composition} gives the composition of the consensus bands. The dominant excess is in sources without a galaxy redshift, which peak in the top 1\% and decline steadily towards lower ranks. This excess strengthens with S/N, rising from an enrichment of 1.8 in the lowest S/N third to 5.8 and 8.8 in the middle and highest thirds, while reliable-redshift galaxies drop from 0.92 to 0.37 and 0.16. QSOs and VIS drop-outs remain small fractions of the top 1\% but are strongly concentrated, with enrichments of 7.4 (95\% Katz log interval 5.3--10.4; \citealt{katz1978}) and 3.0 (2.1--4.2). Stars are depleted in every band, and deblended sources are slightly under-represented in the top 1\% (enrichment 0.93), suggesting that neighbour blending does not drive the consensus.

The individual views concentrate distinct populations (Appendix\,\ref{app:composition_rankings} and Table\,\ref{tab:composition_rankings}). Sources without a galaxy redshift are similarly enriched in the top 1\% of the consensus and the spectrum view, and VIS drop-outs are enriched in every spectral ranking but not in the photometric view. QSOs concentrate in the consensus, latent, and photometric views, whereas the photometric view is the only ranking enriched in the star type (\textit{Gaia} stars alone are also enriched in the consensus and the spectrum view).

\begin{table*}
  \caption{Composition of the consensus ranking. For each type, its share (\%) in a random sample of our catalogue and in random samples of four bands of the consensus percentile (\num{20000} spectra each), with the enrichment (share in the band divided by the share in our catalogue) in parentheses; an asterisk marks an enrichment that differs from one after the Benjamini--Hochberg correction ($q < 0.01$). Types are exclusive and assigned in the order of the table (Sect.\,\ref{sec:composition}). The visual purity is the share of the 50 inspected sources of each type, drawn across the four consensus bands and the rest of the catalogue, whose visual class matches the type, galaxy for the galaxy types and the bright-star mask (Sect.\,\ref{sec:classification}).}
  \label{tab:composition}
  \centering
  \begin{tabular}{lrrrrrr}
    \hline\hline
    \noalign{\smallskip}
    Type & Catalogue & \multicolumn{4}{c}{Consensus band} & Visual \\
     & (\%) & 0--1\% & 1--3\% & 3--5\% & 5--10\% & purity (\%) \\
    \hline
    \noalign{\smallskip}
    Star & 18.0 & 15.9 ($\times$0.88$^*$) & 15.8 ($\times$0.88$^*$) & 13.4 ($\times$0.74$^*$) & 12.4 ($\times$0.69$^*$) & 86 \\
    Bright-star mask & 9.4 & 8.4 ($\times$0.90$^*$) & 10.2 ($\times$1.09$^*$) & 11.4 ($\times$1.21$^*$) & 12.2 ($\times$1.31$^*$) & 82 \\
    VIS drop-out & 0.14 & 0.42 ($\times$2.99$^*$) & 0.29 ($\times$2.10$^*$) & 0.29 ($\times$2.03$^*$) & 0.15 ($\times$1.10) & 78 \\
    QSO & 0.11 & 0.78 ($\times$7.40$^*$) & 0.31 ($\times$2.94$^*$) & 0.29 ($\times$2.70$^*$) & 0.13 ($\times$1.23) & 46 \\
    Galaxy, reliable $z$ & 13.6 & 7.1 ($\times$0.52$^*$) & 10.7 ($\times$0.78$^*$) & 12.9 ($\times$0.95) & 15.2 ($\times$1.12$^*$) & 88 \\
    Galaxy, other $z$ & 51.7 & 37.7 ($\times$0.73$^*$) & 44.6 ($\times$0.86$^*$) & 47.5 ($\times$0.92$^*$) & 49.1 ($\times$0.95$^*$) & 96 \\
    No galaxy $z$ & 7.1 & 29.7 ($\times$4.20$^*$) & 18.1 ($\times$2.56$^*$) & 14.3 ($\times$2.02$^*$) & 10.8 ($\times$1.52$^*$) & 74 \\
    \hline
  \end{tabular}
\end{table*}

\subsection{\label{sec:classification}Blind classification of the types}

The source types in Table\,\ref{tab:composition} rely on archival pipeline classifications. However, these classifications are least reliable when the spectrum or the photometry fails, which is where our anomaly ranking concentrates. To test whether the observed enrichments reflect real populations or archival misclassifications, a random sample of 532 sources, blind to both rank and assigned type, was visually classified. This sample was drawn across the four consensus bands and the rest of the catalogue from the seven types of Table\,\ref{tab:composition} (50 sources per type) and the rare-class archival selections of Sect.\,\ref{sec:recipes}. Ten sources were drawn per band under the pre-Fisher rank-mean consensus, and thus individual band counts vary slightly around ten under the final Fisher bands (e.g., 13 QSOs in the top 1\%). Thirty sources classified for the second time received the same class in 27 cases, giving a chance-corrected agreement of Cohen's $\kappa = 0.86$ \citep{cohen1960}. Visual purity is 74--96\% for the galaxy types and the bright-star mask, 78\% for the VIS drop-outs, and 86\% for the stars. None of these purities differs significantly between the top 10\% and the rest of the catalogue (Fisher exact test, $p \geq 0.17$). Thus, the enrichments of these types are not explained by large failures of the archival classifications at the top of the ranking.

The QSO type is the exception. Its visual purity rises from 2 of 10 below the top 10\% to 12 of 13 in the top 1\% (Kendall's rank correlation between band order and visual confirmation, $\tau = 0.57$, $p = 10^{-5}$; \citealt{kendall1938}). In addition, the SPE redshift was classified correctly for 22 of the 23 visually confirmed active galactic nuclei (AGN) whose redshift could be assessed. To estimate the enrichment of visually confirmed AGN in the top 1\%, we multiply the catalogue enrichment of the QSO type (7.4) by the ratio of its visual purity in the top 1\% to that below the top 10\%, modelling both purities with Beta posteriors under a Jeffreys prior \citep{jeffreys1946}. This yields a median enrichment of 31 (95\% credible interval 13--150). Finally, sources without a galaxy redshift are mostly galaxies (74\%) with colours matching the other inspected galaxies, consistent with galaxies whose spectra fail. This agrees with Sect.\,\ref{sec:visual}, where most of the top 5\% show technical defects, because the defect lies in the spectrum and not in the source.

\subsection{\label{sec:photo_view}What the photometric view finds}

We compared the photometric alarm, that is, the top 5\% of the view (\num{142963} spectra, slightly below 5\% of the full catalogue because about 400 sources lack all nine photometric bands), with a control of \num{139169} spectra drawn below the median of the view. The control sample is matched in S/N decile, number of dithers, and NIR-stack flux to control for depth and brightness as confounding variables. Three groups are over-represented in the alarm. First, \textit{Gaia} stars, selected with the astrometric criterion of Sect.\,\ref{sec:composition}, make up 10.0\% of the alarm, against 5.4\% of the control, and almost all of them lie in the brightest third of our catalogue in S/N. Second, sources with a missing \Euclid band are 13 times more frequent for \IE and 40--70 times for \YE, \JE, and \HE, although they remain rare, with at most 1.5\% of the alarm. Of the VIS drop-outs of our catalogue (Sect.\,\ref{sec:composition}), 16\% are in the alarm. Finally, the rest of the alarm has complete photometry but unusual \Euclid colours, and 15\% of it lies beyond the 99th percentile of the control in robust Mahalanobis distance \citep{mahalanobis1936} in the (\IE$-$\YE, \YE$-$\JE, \JE$-$\HE) colour space (colour outliers), with the covariance of the control from the minimum covariance determinant \citep{rousseeuw1999}. This is expected from the definition of the view, since it flags photometry that the model does not reconstruct, but it does not by itself identify the cause.

The photometric view mostly flags spectra that the other views do not flag, with a Spearman $\rho$ of 0.18 and 0.14 with the spectrum and latent views. In total, 2.4\% of our catalogue (\num{67808} spectra) has a photometric percentile above 0.9 with spectrum and latent percentiles both below 0.5, and a low consensus percentile, with a median of 0.40. Compared with a matched control, these sources are fainter in VIS at the same NIR brightness (median \IE\ of 25.1 against 24.6), and 12.8\% of them are colour outliers, against 0.9\%. Such a mismatch can arise from VIS flux lost outside the aperture, a wrong counterpart, light from a neighbour (bottom panels of Figs.\,\ref{fig:source_examples} and \ref{fig:source_examples2}), or a spectral energy distribution that is unusual outside the NISP wavelength range. Separating these causes requires inspecting the imaging, but the view percentiles directly isolate these sources for photometric follow-up.

\subsection{\label{sec:recipes}Selecting spectra using our catalogue}

Table\,\ref{tab:recipes} gives selections of spectra from our catalogue for a given use, with their thresholds, the number of spectra they keep or select, and their performance on EDF-N. Every selection uses only catalogue columns (Table\,\ref{tab:catalogue_columns_all}) and, for the extreme emission lines and the rare classes, archival quantities, so that it can be applied without our models. The selections are examples, to be adapted to each science case.

\begin{table*}[t]
  \caption{Selection of spectra from our catalogue, the number of spectra they keep or select, and their performance on EDF-N. Clean samples: share of technical spectra among the kept spectra labelled Clean or Technical (25.5\% in the whole catalogue), share of the Clean spectra lost, and share of the confirmed-redshift spectra lost, from cross-validation on the visual labels (Sect.\,\ref{sec:recipe_technical}). Emission-line spectra: purity by eye on the test half of the visually inspected sample and recall of the confirmed-redshift spectra of grade 3 (Sect.\,\ref{sec:recipe_lines}). Extreme emission lines and rare classes (Sects.\,\ref{sec:recipe_extreme} and \ref{sec:recipe_rare}): sample sizes estimated from the random samples of Sect.\,\ref{sec:composition}, and shares confirmed by eye from the blind classification of Sect.\,\ref{sec:classification}. Intervals are 95\% bootstrap intervals. The underlying detector scores are ranked within S/N deciles; \texttt{anomaly\_percentile\_snrbin} is additionally re-ranked within each S/N decile, while \texttt{anomaly\_percentile} and the \texttt{view\_pct\_*} columns are global catalogue percentiles.}
  \label{tab:recipes}
  \centering
  \footnotesize
  \begin{tabular}{>{\raggedright\arraybackslash}p{2.6cm}>{\raggedright\arraybackslash}p{6.2cm}r>{\raggedright\arraybackslash}p{5.0cm}}
    \hline\hline
    \noalign{\smallskip}
    Use & Selection & Spectra & Performance on EDF-N \\
    \hline
    \noalign{\smallskip}
    Clean sample, purity & keep if \texttt{anomaly\_percentile\_snrbin} $< 0.85$ & \num{2430702} & technical 19.1\%; Clean lost 9.4\%; confirmed $z$ lost 24.8\% \\
    Clean sample, balanced & keep if \texttt{view\_pct\_latent} $< 0.7$, \texttt{spike\_zmax} $< 34.3$, and \texttt{ndith\_median} $> 4$ & \num{1817620} & technical 13.1\%; Clean lost 24.6\%; confirmed $z$ lost 39.5\% \\
    Clean sample, completeness & keep if \texttt{anomaly\_percentile\_snrbin} $< 0.5$ & \num{1429819} & technical 11.4\%; Clean lost 41.1\%; confirmed $z$ lost 71.2\% \\
    Emission-line spectra, purity & \texttt{view\_pct\_local} $\geq 0.95$, \texttt{local\_sign} $= +1$,
    and \texttt{local\_width} $\geq 3$ & \num{74033} & lines by eye 81.0\% [64.2, 93.2]; recall 34.6\% \\
    Emission-line spectra, balanced & \texttt{view\_pct\_local} $\geq 0.85$, \texttt{local\_sign} $= +1$, and \texttt{local\_width} $\geq 3$ & \num{208651} & lines by eye 63.1\% [48.0, 76.6]; recall 66.3\% \\
    Extreme emission lines & archival extreme lines and the balanced emission-line selection & about 7500 & confirmed by eye 67\% [40, 89], against 32\% [10, 61] for the archival selection alone \\
    QSOs & archival QSO type and \texttt{anomaly\_percentile} $\geq 0.99$ & about 220 & AGN by eye 12 of 13 \\
    VIS drop-outs & archival VIS drop-outs, at any percentile & about 3900 & drop-outs by eye 70--90\% in every consensus band \\
    Photometric mismatch & \texttt{view\_pct\_photo} $> 0.9$, and \texttt{view\_pct\_spec} and \texttt{view\_pct\_latent} $< 0.5$ & \num{67808} & purity not measured (Sect.\,\ref{sec:photo_view}) \\
    \hline
  \end{tabular}
\end{table*}

\subsubsection{\label{sec:recipe_technical}Clean samples}
A stacked spectrum or a training set needs a sample without technical spectra, which make up 25.5\% of the spectra labelled Clean or Technical (excluding the 2.4\% labelled Atypical; 24.9\% of the whole catalogue). We searched for selections that remove them on the visual labels of Sect.\,\ref{sec:validation_design}, using the Technical and Clean spectra with their Horvitz--Thompson weights. We compared cuts with one, two, or three thresholds on the catalogue columns, and decision trees of depth two and three \citep{breiman1984}, in a five-fold cross-validation repeated five times, so that every selection is chosen on four fifths of the labels and measured on the rest. We scored each selection with the $F_\beta$ score \citep{vanrijsbergen1979},

\begin{equation}
  F_\beta = \frac{(1+\beta^2)\,P\,R}{\beta^2 P + R}\;,
  \label{eq:fbeta}
\end{equation}

where the precision (purity) $P$ is the share of the removed spectra that are technical, the recall (completeness) $R$ is the share of all technical spectra that are removed, and $\beta$ sets their relative weight: $\beta = 0.5$ favours purity; $\beta = 1$ balances the two; and $\beta = 2$ favours completeness. A more complex selection replaced a simpler one only if it raised $F_\beta$ by more than one standard error over the 25 test folds and used the same columns in at least 60\% of them, a rule fixed before the search. Decision trees did not improve on the cuts. As a ceiling, a gradient-boosted classifier \citep{friedman2001} using all the catalogue columns reaches an AUC of 0.795 against the visual labels, against 0.758 for the latent view alone on the same test folds.

Table\,\ref{tab:recipes} lists the resulting purity, balanced, and completeness selections. The balanced cut removes the top 30\% of the latent view (\num{857896} spectra), the top 5\% of \texttt{spike\_zmax} (\num{142972} spectra), and spectra with at most four dithers (\num{188180} spectra). It reduces the technical fraction while coming close to the gradient-boosted classifier in $F_1$ (0.557 against 0.571), leaving little room for improvement from the catalogue columns alone. For example, a user who stacks spectra and accepts the loss of a quarter of the Clean spectra can take the balanced selection, which halves the share of technical spectra. Every cut removes confirmed-redshift spectra faster than Clean ones because strong emission lines are unusual (Sect.\,\ref{sec:visual}). At a fixed 20\% removal budget, cutting on the latent view removes as many technical spectra as the consensus while losing fewer confirmed-redshift spectra (24.7\% against 32.8\%), making it preferable for emission-line samples. Removing only the top 5\% of the consensus removes 14.4\% of the technical spectra and leaves 23.0\% of the kept spectra technical.

\subsubsection{\label{sec:recipe_lines}Emission-line spectra}
The local residual alarm (Sect.\,\ref{sec:local}) selects emission-line spectra using the local percentile, sign, and feature width. We tuned thresholds on EDF-N using recall on the 712 grade-4 spectra (all with H$\alpha$ S/N $\geq 5$) and Horvitz--Thompson-weighted purity (clear or uncertain emission lines) on half of the visually inspected sample, maximising $F_{0.5}$, $F_1$, and $F_2$ (Eq.\,\ref{eq:fbeta}) over local percentiles (0.50--0.99), minimum widths (1, 3, and 7 pixels), signs, and an optional spectrum-view cut. We evaluated the chosen cuts on the other half of the inspected sample and on the 1843 grade-3 spectra with H$\alpha$ S/N $\geq 5$. Because $F_1$ and $F_2$ select the same cut, two selections result (Table\,\ref{tab:recipes}), with visual purities of 81.0\% and 63.1\% against an emission-line rate of 12\% in our catalogue; the balanced cut recovers 83.2\% of inspected spectra with clear lines. In both selections, 99--100\% of the strongest local features in selected grade-3 spectra lie within three pixels of an expected SPE line (against 5--6\% for shuffled redshifts). Conversely, restricting local alarms to single-pixel features isolates spikes (95\% of alarmed isolated spikes are one pixel wide; Sect.\,\ref{sec:visual}), selecting \num{47254} spectra.

\subsubsection{\label{sec:recipe_extreme}Extreme emission lines}

Archival SPE Gaussian fits select extreme emission-line candidates with rest-frame equivalent width above 300\,\AA\ in H$\alpha$, [\ion{O}{iii}]\,$\lambda5007$ (scaled by 0.75 for the $\lambda5007$ doublet share), H$\beta$, or [\ion{O}{ii}]\,$\lambda3727$, line S/N $\geq 5$, and a good or acceptable fit. This archival selection yields about \num{30000} spectra, of which only 32\% [10, 61] are visually confirmed. Intersecting it with our balanced emission-line selection retains roughly half of the confirmed emitters while doubling purity (Table\,\ref{tab:recipes}); using the purity emission-line selection instead keeps about 3700 spectra at 79\% [44, 100] confirmation, and cutting the spectrum view at 0.95 gives 63\% [40, 86] across about 3000 spectra.

\subsubsection{\label{sec:recipe_photo}Spectra with a photometric mismatch}

The photometric-mismatch selection in Table\,\ref{tab:recipes} isolates sources with anomalous photometry and ordinary spectra (Sect.\,\ref{sec:photo_view}). Its visual purity is unmeasured because our visual labels assess spectra rather than photometry. A photometric alarm does not imply a defective spectrum, as 12.1\% of confirmed-redshift spectra fall in the top 5\% of the photometric view.

\subsubsection{\label{sec:recipe_rare}Rare classes}
We tested pre-defined archival selections for four rare classes: the extreme emission lines above; VIS drop-outs that are not stars and lie outside bright-star masks; $z > 2.5$ candidates (reliable SPE or PHZ redshift); and the QSO type of Sect.\,\ref{sec:composition}. VIS drop-outs are concentrated (3.1\% in the top 1\% and 17\% in the top 10\%), but their visual purity is already 70--90\% in every band, so the archival cut alone is preferable (Table\,\ref{tab:recipes}). By contrast, QSO purity rises sharply with rank (from 2 of 10 below the top 10\% to 12 of 13 in the top 1\%; Sect.\,\ref{sec:classification}). Extreme-line candidates are only mildly concentrated (1.4 times in the top 1\% of the consensus; Table\,\ref{tab:composition_rankings}), and $z > 2.5$ candidates (about \num{96000} spectra) only weakly (1.2 times in the top 1\%, and 12\% in the top 10\%, with at most 2 of 10 visually confirmed per band). Even where enriched, rare classes remain small fractions of the top 1\% (0.42\% VIS drop-outs, 1.4\% extreme lines), so the ranking works as a pre-filter combined with archival cuts rather than a standalone classifier.

No selection isolates unusual astrophysical spectra. The 22 inspected spectra labelled Atypical make up at most 3\% of the top 5\% of any ranking, close to their 2.4\% share of our catalogue. A search for unusual sources therefore needs a pre-filter, by a view or by archival quantities, followed by visual inspection.

The selections of this section rest on the 953 visually inspected spectra, of which 115 show emission lines, and on about ten inspected sources per class and consensus band in the composition study, so their purities have wide intervals. A larger visual inspection would narrow them (Sect.\,\ref{sec:limitations}).

\section{\label{sec:Discussion}Discussion}

\subsection{\label{sec:disc_consensus}What a consensus can and cannot do}

Section\,\ref{sec:complementarity} illustrates the classic accuracy--diversity trade-off of outlier ensembles \citep{zimek2014ensembles,campos2016evaluation}. Even though Fisher's method amplifies extreme tails more than a rank average, combining nine terms reduces uncorrelated noise, improving reproducibility and reducing noise alarms, at the cost of diluting anomalies seen by a single view. Because six of the nine terms come from the latent space, the latent view alone matches the visual-label agreement of the consensus with fewer noise alarms. The consensus is therefore a general-purpose ordering rather than the optimal ranking for every anomaly class.

Our catalogue can therefore be used in several ways, which Sect.\,\ref{sec:recipes} and Table\,\ref{tab:recipes} give as selections with their numbers of spectra and measured performance. To search for a given class, one can use the ranking that recovers it best or select its alarm: the spectrum view and the local residual alarm for narrow features, such as extreme lines and spikes; the consensus itself for continuum breaks and broad lines, which no single view recovers better; and the photometric view for inconsistencies between the spectrum and the photometry. For the spectrum view, the price of this sensitivity is almost four times as many false alarms from noise as in the consensus.

\subsection{\label{sec:limitations}Limitations}

The main limitations of our catalogue are the following.
\begin{itemize}
  \item Detection of some defects: isolated spikes and oscillations are found weakly against the noise of the whole spectrum, and plateaus and masked blocks hardly at all, with recalls of at most 15\% at a 5\% budget; the local residual alarm finds 96\% of the injected spikes, but it is not part of the ranking.
  \item Quality flags: some defects carry no flag, such as the low-level oscillations, while \texttt{EXT\_PBR} is set more often on emission lines than in the continuum, so the loss down-weights the lines; bitmasks that separate unreliable pixels from real lines would help both the scientific use of the spectra and methods such as ours.
  \item Depth: the flag rate depends on the number of dithers, and the top of the ranking is dominated by technical defects, so the catalogue is not a list of astrophysical anomalies.
  \item Reproducibility: our catalogue comes from one training of each model, and a second training on the same spectra agrees for 88\% of the top 5\%, without the effect of choosing other training spectra; the photometric view is less reproducible (Spearman $\rho = 0.70$ between trainings), although 89\% of the top 1\% of one training is in the top 5\% of the other, and most of the disagreement lies at intermediate ranks and low S/N.
  \item Training spectra: the \num{91943} spectra from the training and validation subset (3.2\% of our catalogue) are reconstructed slightly better, and 3.9\% of them are in the top 5\% of the consensus, against 5.0\% of the other spectra; the catalogue marks them (\texttt{in\_training}), and scoring each spectrum with models that did not see it would remove the effect.
    \item Visual inspection: one inspector labelled the quality of the spectra, with a repeatability of 80\% on 20 spectra, and checked the archival types on ten sources per type and band. This implies that the purities of the selections of Sect.\,\ref{sec:recipes} have wide intervals; a larger visual inspection campaign in EDF-N is planned to narrow them and release refined selections for community use.
\end{itemize}

\section{\label{sec:Conclusions}Conclusions}

We applied \texttt{Anomalus} to all \num{3111371} \Euclid DR1 NISP red-grism spectra in EDF-N, combined with nine-band MER and HSC 1-FWHM aperture photometry. Deterministic stage-0 filtering sets aside \num{251719} spectra (8.1\%) affected by severe negative-flux offsets or isolated spikes, leaving an anomaly-ranked output catalogue of \num{2859652} spectra.

In EDF-N, the highest-ranked spectra are predominantly technical defects: about a quarter of the catalogue shows visible defects, rising to 72\% in the top 5\%, while sources without a galaxy redshift are 4.2 times more frequent in the top 1\% than in the full sample. Because defects concentrate in spectra combined from few dithers, this fraction is expected to decrease as later releases accumulate more visits. The primary operational use of the ranking is therefore quality control, providing a prioritised target list for re-extraction with tools such as \texttt{GELSA},\footnote{\url{https://github.com/elsa-euclid/gelsa-notebooks/}} developed within the ELSA project\footnote{\url{https://elsa-euclid.github.io/}}.

Ranking detector scores within S/N deciles is essential: without it, the faintest spectra dominate the top of the catalogue and the AUC against visual defect labels drops from 0.75 to 0.61. Combining both models with Fisher's method yields a reproducible consensus (87.6\% top-5\% overlap between trainings), whereas single views retain sensitivity to anomalies that the consensus dilutes, such as narrow emission lines in the spectrum view and colour or counterpart mismatches in the photometric view. Reporting one percentile and one alarm per view alongside the consensus preserves both stability and single-view sensitivity.

Beyond quality control, the catalogue and models support several scientific applications (quantified in Sect.\,\ref{sec:recipes} and Table\,\ref{tab:recipes}).
\begin{itemize}
  \item Clean samples for spectral stacking and population studies: applying the balanced cut on the latent view, \texttt{spike\_zmax}, and dither count retains \num{1.82e6} spectra while halving the technical-defect fraction from 25.5\% to 13.1\%, at the cost of a quarter of the Clean spectra and 40\% of the confirmed-redshift spectra.
  \item Emission-line and extreme-line galaxy searches: selecting positive local-residual features at least three pixels wide yields emission-line samples with 63--81\% visual purity, and combining this cut with archival SPE line fits raises the visual confirmation rate of extreme emission-line candidates from 32\% to 67--79\%.
  \item Pre-filtering for AGN and photometric mismatches: combining the archival QSO class with the top 1\% of the consensus isolates roughly 220 candidates with high visual AGN purity (12 of 13 inspected; visually confirmed AGN are about 30 times more frequent in the top 1\% than in the catalogue), while the \num{67808} sources (2.4\%) with a high photometric percentile and ordinary spectra form a follow-up list for close pairs, blended counterparts, and unusual spectral energy distributions (Appendix\,\ref{app:examples}).
\end{itemize}

The framework is not specific to EDF-N. Because the other Euclid Deep and Wide fields share the same instruments and SIR pipeline, the spectrum-only \texttt{DilatedVAE} and ranking workflow can be applied to them, although this remains to be tested, while the multi-modal \texttt{HybridVAE} also requires retraining where the ground-based photometric bands differ.

\section*{Data availability}
The \Euclid DR1 spectra and photometry used in this work were released as part of the DR1 Foundation \citep{DR1cite}, accessed through ESA Datalabs \citep{Datalabscite}. The \texttt{Anomalus} catalogue of the EDF-N DR1 spectra is not yet public; we intend to release it, and until then it is available from the first author on request. The \texttt{Anomalus} code will be made public after publication at \url{https://github.com/pedro-acunha/anomalus-euclid}.

\section*{AI-use disclosure}
We used Gemini 3.1 Pro and 4 Neon (Google), as well as Claude Opus 5.5 (Anthropic), for grammar editing, code debugging, and HPC/GPU optimisation. The authors set every decision rule before the tests and checked every result and every AI-suggested citation (when applicable). The authors take full responsibility for the content of this manuscript.

\begin{acknowledgements}
\AckDRone
\AckDatalabs
\AckEC 
\AckCosmoHub
This work has made use of data from the European Space Agency (ESA) mission \textit{Gaia} (\url{https://www.cosmos.esa.int/gaia}), processed by the \textit{Gaia} Data Processing and Analysis Consortium (DPAC, \url{https://www.cosmos.esa.int/web/gaia/dpac/consortium}). Funding for the DPAC has been provided by national institutions, in particular the institutions participating in the \textit{Gaia} Multilateral Agreement. This work made use of \texttt{astroquery} \citep{2019AJ....157...98G}.

``ELSA: Euclid Legacy Science Advanced analysis tools'' (Grant Agreement no. 101135203) is funded by the European Union. Views and opinions expressed are however those of the author(s) only and do not necessarily reflect those of the European Union or Innovate UK. Neither the European Union nor the granting authority can be held responsible for them. UK participation is funded through the UK Horizon guarantee scheme under Innovate UK grant 10093177. The authors acknowledge the use of computational resources from the parallel computing cluster of the Open Physics Hub (\url{https://site.unibo.it/openphysicshub/en}) at the Physics and Astronomy Department in Bologna.
\end{acknowledgements}

\bibliography{Euclid,external} 

\begin{appendix}

\section{\label{pre_processing_tests}Stage-0 threshold robustness}

We tested the isolated-spike criterion of stage 0 (Sect.\,\ref{sec:feature_eng}) on all \num{3111371} EDF-N spectra, with spike levels of significance of $5\sigma$, $6\sigma$, and $7\sigma$ and spike fractions from 0.5\% to 5\%. The adopted setting, $6\sigma$ and 1.5\%, rejects 8.1\% of the spectra, against 7.6\% without the spike criterion (a difference of 0.45 percentage points). The settings one step away ($5\sigma$ or $7\sigma$ at 1.5\%, or 1\% or 2\% at $6\sigma$) keep the rejected percentage between 7.9\% and 8.7\%, and reject the same share of confirmed-redshift spectra. In the visually inspected sample, every spectrum rejected by stage 0 is rejected by the negative-flux criterion, and not by the spike criterion. Of the 1465 spectra of the redshift-validation sample labelled Clean (Sect.\,\ref{sec:validation_design}), 11 (0.8\%) are rejected. All of them have a signal close to zero, with a median S/N of 0.5, against 6.4 for the Clean spectra that are kept. Thus, a stage-0 rejection means that a spectrum is not usable as delivered, and not necessarily that its extraction is defective. Rejecting these spectra, rather than training on them, keeps the models from learning negative offsets as normal.

\section{\label{app:preproc_tests}Preprocessing and combination tests}
We fixed the preprocessing, the form of the loss, and the combination rule with paired injection tests, each with a rule declared before it was run. Below we summarise the input-smoothing, combination-rule, and missing-photometry tests (Table\,\ref{tab:app_preproc}).

\begin{itemize}
    \item Smoothing: On a separate subset of \num{10537} EDF-N spectra that pass stage 0 (three trainings per setting, with its own injections and re-noised copies), we compared unsmoothed flux against a Gaussian ($\sigma = 1$ pixel), a three-pixel median \citep{velleman1980definition}, and a third-order five-pixel Savitzky--Golay filter \citep{schafer2011savitzky}. For the \texttt{DilatedVAE} (Table\,\ref{tab:app_preproc}), Gaussian smoothing improved both sensitivities and noise alarms while staying within the pre-declared tolerance on reproducibility (confirmed on three additional trainings); Savitzky--Golay gained less and median filtering fell outside tolerance. For the \texttt{HybridVAE}, the Gaussian and Savitzky--Golay filters raised the sensitivity, but every filter lowered the agreement between trainings beyond the tolerance (0.68 against 0.71). Comparing the ensemble with smoothing on the \texttt{DilatedVAE} alone against smoothing both models showed that smoothing both gave the highest sensitivity and fewest noise alarms, so both models use the Gaussian filter.

\item Combination rule: On the same subset with Gaussian smoothing, we compared the weighted rank mean (model weights 2/3 and 1/3, latent view counted as five scores) against a view-balanced mean, the maximum score, a robust $z$-score combination (subtracting the median and dividing by $1.4826\,\mathrm{MAD}$), and Fisher's method across two independent sets of three ensembles (selection and confirmation). An alternative replaced the rank mean only if it stayed within tolerance on every measure and raised the mean of $s_{\rm sci}$, $s_{\rm tech}$, and the 5\% recall of photometric mismatches (colour tilts and band shifts) by at least 0.01 in both sets. Only Fisher's method passed, with gains of 0.046 and 0.048 (Table\,\ref{tab:app_preproc}), while the other three alternatives fell outside tolerance. Checked on real spectra, switching from rank mean to Fisher's method changed the visual-label AUC (excluding isolated spikes) by $-0.008$ (95\% paired bootstrap interval [$-0.020$, $+0.004$]), the percentage of Clean spectra in the top 5\% by $-3.2$ percentage points (from 31.0\% to 27.8\%), and the confirmed-redshift flag rate from 6.2\% to 6.5\%, all within our declared limits. On the development set of Sect.\,\ref{sec:training} (outside the selection rule), Fisher's method likewise improved $s_{\rm sci}$ and reproducibility with a small trade-off in $s_{\rm tech}$ (Table\,\ref{tab:app_preproc}).

\item Missing photometry: On the development set, flagging missing bands rather than imputing them with the median reduced the Spearman correlation between the photometric view and the number of missing bands from 0.22 to 0.05. Top-5\% agreement of the photometric view between trainings (0.66 against 0.70), recall of brightness-only shifts (27\% against 29\%), and mean recall across all three photometric mismatch classes (colour tilts, band shifts, and photometry swaps; 0.65) remained essentially unchanged.
\end{itemize}

\begin{table}[t]
  \centering
  \footnotesize
  \setlength{\tabcolsep}{3.5pt}
  \caption{Summary of the input-smoothing and combination-rule tests of Appendix\,\ref{app:preproc_tests}. Metrics follow Sect.\,\ref{sec:validation_design}; ``Photo'' is the mean 5\% recall of colour tilts and band shifts.}
  \label{tab:app_preproc}
  \begin{tabular}{@{}lccccc@{}}
    \hline\hline
    \noalign{\smallskip}
    Setting & $s_{\rm sci}$ & $s_{\rm tech}$ & Noise & Agree & Photo \\
     & & & (\%) & & \\
    \hline
    \noalign{\smallskip}
    \multicolumn{6}{@{}l}{\textit{Smoothing (10\,537-spectrum subset)}} \\
    \texttt{DilatedVAE}, raw & 0.75 & 0.48 & 3.6 & 0.81 & \dots\\
    \texttt{DilatedVAE}, Gaussian & 0.85 & 0.60 & 2.3 & 0.79 & \dots\\
    \texttt{HybridVAE}, raw & 0.79 & 0.52 & \dots& 0.71 & \dots\\
    \texttt{HybridVAE}, Gaussian & 0.85 & 0.62 & \dots& 0.68 & \dots\\
    Ensemble, unsmoothed & 0.78 & 0.49 & 3.0 & 0.82 & \dots\\
    Ensemble, \texttt{DilatedVAE} only & 0.86 & 0.58 & 2.2 & 0.81 & \dots\\
    Ensemble, both Gaussian & 0.87 & 0.61 & 2.0 & 0.78 & \dots\\
    \noalign{\smallskip}
    \multicolumn{6}{@{}l}{\textit{Combination rule (10\,537-spectrum subset)}\tablefootmark{a}} \\
    Rank mean (sel.) & 0.872 & 0.613 & 2.0 & 0.78 & 0.07 \\
    Fisher (sel.) & 0.875 & 0.597 & 1.5 & 0.82 & 0.22 \\
    Rank mean (conf.) & 0.866 & 0.605 & 1.9 & 0.79 & 0.08 \\
    Fisher (conf.) & 0.880 & 0.594 & 1.4 & 0.82 & 0.22 \\
    \noalign{\smallskip}
    \multicolumn{6}{@{}l}{\textit{Combination rule (20\,000-spectrum development set)}} \\
    Rank mean & 0.870 & 0.556 & 3.9 & 0.854 & 0.08 \\
    Fisher & 0.903 & 0.527 & 3.8 & 0.876 & 0.10 \\
    \hline
  \end{tabular}
  \tablefoot{``Agree'' is the top-5\% overlap between independent trainings; dashes indicate metrics not part of that comparison. \tablefoottext{a}{``sel.'' and ``conf.'' denote the two independent sets of three ensembles used for selection (seeds 1--3) and confirmation (seeds 4--6).}}
\end{table}

\section{\label{app:architectures}Representation learning architectures}

The final ensemble uses the \texttt{DilatedVAE} and the \texttt{HybridVAE} (Sect.\,\ref{sec:ensemble_architectures}). We also trained three further architectures as candidates, not kept in the final ensemble (Appendix\,\ref{app:model_selection}). At the end of this appendix, we describe them briefly, and Table\,\ref{tab:architecture_summary} summarises all five.

\begin{itemize}
  \item Dilated VAE \citep{2020arXiv201109744L}: the \texttt{DilatedVAE} model captures features at multiple scales by using 1D convolutional layers with increasing dilation rates. The convolution for pixel $i$ with dilation rate $\ell$ is defined as
  \begin{equation}
(f *_\ell k)(i) = \sum_{m=0}^{K-1} f\!\left[i + \ell \left(m - \lfloor K/2 \rfloor\right)\right]\,k(m)\;,
\end{equation}
    where $f$ is the input flux, $k$ is a kernel of size $K$, and $m$ runs over the kernel elements. The kernel thus samples every $\ell$-th pixel, so that its receptive field grows with $\ell$ without adding parameters. As summarised in Table\,\ref{tab:architecture_summary}, the encoder stacks four dilated convolutional blocks (batch normalisation, \texttt{ReLU}, and factor-2 max-pooling), followed by three transformer blocks (4 heads, key dimension 32, feed-forward dimension 128) and two dense layers predicting the 10-dimensional latent mean and log-variance. The decoder mirrors the encoder with a dense layer, three transformer blocks, four upsampling and non-dilated convolutional blocks (256 to 32 channels, kernels 7 to 41, batch normalisation, \texttt{ReLU}), and a final linear 1-channel convolution (kernel 41) cropped to the input length.

   \item Multi-modal VAE: the \texttt{HybridVAE} combines a spectral branch (three non-dilated convolutional blocks with kernels of 41, 21, and 11 pixels and 32, 64, and 128 channels, with layer normalisation, \texttt{ReLU}, and factor-2 max-pooling, followed by three transformer blocks and a 128-unit dense layer; Table\,\ref{tab:architecture_summary}) with a photometric branch taking 18 inputs (nine scaled fluxes and nine observed-band flags) through two 128-unit dense layers with layer normalisation and 0.1 dropout after the first. Each branch is projected to 128 dimensions, reshaped to a single token ($1\times 128$), and passed to the single-token attention projection (implemented as a four-head attention layer with key dimension 32, using the spectral token as query and the photometric token as key and value). Because both sequences have length one, the \texttt{softmax} weight is identically unity and the layer reduces to a learned linear projection of the photometric embedding, concatenated with the spectral projection and mapped via a 128-unit dense layer to the 16-dimensional latent space. From a shared 128-unit layer, the spectral decoder mirrors the encoder (two dense layers, three transformer blocks, three upsampling-convolution blocks with 64, 32, and 1 channels) while the photometric decoder reconstructs the nine fluxes via 32- and 64-unit dense layers and a linear output, weighted by $\alpha = 0.1$ in the total loss. The latent dimension (16), base learning rate ($3\times10^{-4}$ at batch 64), and $\alpha = 0.1$ were selected from a six-setting grid on 733 EDF-N spectra as the only configuration outperforming PCA reconstruction across all three trainings (whereas $\alpha = 1$ did not).
\end{itemize}

Candidates: The three candidates are: the \texttt{ResNetAE}, a deterministic autoencoder built from residual convolutional blocks with identity shortcuts \citep{he2016deep}; the \texttt{ConvVAE}, a convolutional VAE with max-pooling \citep{masci2011stacked}; and \texttt{SpecPT}, an adaptation of the convolutional and transformer encoder of \citet{2025ApJ...988..139P}, with a convolutional decoder and our weighted Huber loss. All three have three transformer blocks in the bottleneck, a latent dimension of 10, and the same two-channel input as the final models.

\begin{table*}[t]
\centering
\caption{The two models of the final ensemble and the three candidates.}
\label{tab:architecture_summary}
\begin{tabular}{l p{7cm} p{6.5cm}}
\hline\hline
\noalign{\smallskip}
Architecture & Layers & Role \\
\hline
\noalign{\smallskip}
\texttt{DilatedVAE} & Conv blocks (kernels 41, 21, 11, 7; channels 32--256; dilations 1--8); 3 transformer blocks & Final ensemble (4 of 9 Fisher terms; weight 2/3 in views and local alarm) \\
\texttt{ResNetAE} & Conv layer (32 filters, size 41); residual blocks (filters 64--256, sizes 21--7); 3 transformer blocks & Candidate \\
\texttt{ConvVAE} & Conv layers (kernel widths 41, 21, 11, 7); max-pooling; 3 transformer blocks & Candidate \\
\texttt{SpecPT} & Conv layers (41, 21, 11); 3 transformer blocks; convolutional decoder & Candidate \\
\texttt{HybridVAE} & Spectral branch (3 conv blocks, 3 transformers); photometric branch (2 dense layers); single-token attention fusion (4 heads) & Final ensemble (5 of 9 Fisher terms; weight 1/3 in views and local alarm); photometric view \\
\hline
\end{tabular}
\tablefoot{All architectures use a latent dimension of 10, except the \texttt{HybridVAE} (16). Every model ingests two channels per pixel, the flux and the pixel weight; the \texttt{HybridVAE} also ingests the nine scaled photometric fluxes and nine observed-band flags.}
\end{table*}

\section{\label{app:vae}Variational autoencoder}

We use VAEs because they map each spectrum to a distribution rather than to a single point. The Kullback--Leibler term of their loss then favours a smooth latent space in which similar spectra lie close to each other, which the latent-space scores of Sect.\,\ref{sec:latent_choice} use. In these models, an encoder maps a spectrum $x \in \mathbb{R}^D$ to a Gaussian approximate posterior with diagonal covariance over a latent vector $z \in \mathbb{R}^d$, $d \ll D$ (ten dimensions for the \texttt{DilatedVAE}, sixteen for the \texttt{HybridVAE}),
\begin{equation}
q_\phi(z|x) = \mathcal{N}\!\left\{z;\,\mu_\phi(x),\,\mathrm{diag}[\sigma^2_\phi(x)]\right\}\;,
\end{equation}
where $\mu_\phi(x)$ and $\sigma^2_\phi(x)$ are the mean and the variance predicted by the encoder with parameters $\phi$. Then, a decoder $p_\theta(x|z)$, with parameters $\theta$, reconstructs the spectrum from a sample of $z$, and the prior is $p(z) = \mathcal{N}(0, I)$, with $I$ the identity matrix. The networks minimise a $\beta$-weighted form of the negative evidence lower bound (ELBO),
\begin{equation}
  \mathcal{L}(\theta, \phi; x) = \mathcal{L}_{\text{recon}} + \beta\,\mathcal{L}_{\rm KL}\;,
\end{equation}
where $\mathcal{L}_{\text{recon}}$ is the weighted Huber loss of Eq.\,(\ref{eq:weighted_huber_final}), and $\mathcal{L}_{\rm KL}$ is the Kullback--Leibler divergence of $q_\phi(z|x)$ from the prior, normalised per pixel. For the \texttt{HybridVAE}, $\mathcal{L}_{\text{recon}}$ also includes the photometric Huber loss ($\delta = 1.0$, averaged over observed bands), weighted by $\alpha = 0.1$ (Appendix\,\ref{app:architectures}). The weight $\beta$ sets the trade-off between reconstruction accuracy and the smoothness of the latent space \citep[e.g.,][]{2019arXiv190602691K,higgins2017}. To prevent posterior collapse, in which the decoder ignores the latent vector \citep{bowman2016}, we hold $\beta$ at zero for the first 10 epochs and then increase it to $\beta_{\max} = 0.1$ over 20 epochs with a cosine schedule. The latent-space scores of Sect.\,\ref{sec:latent_choice} are computed on the latent means $\mu_\phi$.

\section{\label{app:catalogue_columns}Catalogue columns}
Table\,\ref{tab:catalogue_columns_all} lists every column of the catalogue, where percentiles are ranks between 0 and 1 within the catalogue. Unless stated otherwise, we rank each score within the S/N decile of the spectrum before it enters a view or the consensus (Sect.\,\ref{sec:views}). Pixel positions refer to the 501 pixels of the trimmed wavelength grid (Sect.\,\ref{sec:feature_eng}).

\begin{table*}[ht]
\centering
\caption{Columns of the \texttt{Anomalus} catalogue.}
\label{tab:catalogue_columns_all}
\footnotesize
\begin{tabular}{@{}l p{13.1cm}@{}}
\hline\hline
\noalign{\smallskip}
Column & Description \\
\hline
\noalign{\smallskip}
\multicolumn{2}{@{}l}{\textit{Identification and ranking}} \\
\texttt{object\_id} & \Euclid MER object identifier \\
\texttt{anomaly\_score} & consensus score $S_{\rm cons}$ (Sect.\,\ref{sec:consensus}): Fisher combination, the mean of $-2\ln p$ over the scores of both models \\
\texttt{anomaly\_percentile} & consensus percentile $p_{\rm cons}$, the rank of \texttt{anomaly\_score} in the catalogue; the catalogue ranking \\
\texttt{anomaly\_percentile\_snrbin} & rank of \texttt{anomaly\_percentile} within the S/N decile of the spectrum, for selections made per S/N decile \\
\texttt{score\_dilated}, \texttt{score\_hybrid} & model score $S_m$ of each model: mean of the ranks of its reconstruction error (and photometric error) and of the mean rank of its latent-space scores, counted as five scores; not used in the consensus \\
\texttt{n\_members\_alarm} & number of models (0--2) with their own score $S_m$ in their top 5\% \\
\noalign{\smallskip}
\multicolumn{2}{@{}l}{\textit{Views and alarms}} \\
\texttt{view\_pct\_spec} & spectrum-view percentile $p_{\rm spec}$: weighted rank of the spectral reconstruction errors \\
\texttt{view\_pct\_latent} & latent-view percentile $p_{\rm lat}$: weighted rank of the $k$NN, LOF, and Isolation Forest scores of both models \\
\texttt{view\_pct\_photo} & photometric-view percentile $p_{\rm photo}$: rank of the photometric reconstruction error of the \texttt{HybridVAE} \\
\texttt{view\_pct\_local} & percentile of the local residual score $S_{\rm loc}$ (Sect.\,\ref{sec:local}); reported, not part of the ranking \\
\texttt{view\_alarm} & views in their own top 5\% (\texttt{spec}, \texttt{latent}, \texttt{photo}, and \texttt{local} for the local residual), separated by ``+''; empty if none \\
\texttt{dominant\_view} & \texttt{spec} or \texttt{latent}: whether the reconstruction-error part (spectral, plus photometric for \texttt{HybridVAE}) or the latent-space part of the model scores is higher \\
\noalign{\smallskip}
\multicolumn{2}{@{}l}{\textit{Strongest local residual feature}} \\
\texttt{local\_sign} & $+1$ for an excess over the reconstruction (emission-like), $-1$ for a deficit (absorption-like) \\
\texttt{local\_pix} & centre pixel of the feature (0--500) \\
\texttt{local\_width} & width of the feature in pixels (1, 3, 7, or 15) \\
\texttt{local\_member} & model whose local residual score ranks higher, and from which the three columns above are taken \\
\noalign{\smallskip}
\multicolumn{2}{@{}l}{\textit{Spectrum and photometry quality (not ranked)}} \\
\texttt{snr} & median of the raw flux divided by the pixel error $\sqrt{\mathrm{VAR}}$ over pixels with finite flux, positive variance, and \texttt{NOT\_USE} unset \\
\texttt{snr\_bin} & S/N decile of the spectrum (0--9), within which the scores are ranked \\
\texttt{spike\_zmax} & largest absolute deviation of the raw flux from its seven-pixel running median, excluding 15 edge pixels per side, in units of the pixel error $\sqrt{\mathrm{VAR}}$ (raw-spectrum spike diagnostic, not the stage-0 filter) \\
\texttt{ndith\_median} & median number of dithers per pixel over the same pixels as \texttt{snr} \\
\texttt{photo\_recon\_percentile\_hybrid} & rank of the photometric reconstruction error over the whole catalogue, without the S/N strata \\
\texttt{in\_training} & \texttt{True} if the spectrum belonged to the training/validation subset \\
\hline
\end{tabular}
\end{table*}

\section{\label{app:model_selection}Selection of the two models}
We selected the two models of the final ensemble from the five candidate architectures of Appendix\,\ref{app:architectures} in three steps, each with a rule declared before it was run. We trained all candidates on the \num{100000} spectra of Sect.\,\ref{sec:training} with two random seeds, and compared them on the development set with the measures of Sect.\,\ref{sec:validation_design}. These tests used the latent-space scores compared in Appendix\,\ref{app:latent_scores}, before the final three were adopted, and a weighted rank mean of the model scores as consensus, before Fisher's method was adopted (Appendix\,\ref{app:preproc_tests}). For Sect.\,\ref{sec:Results}, we recomputed all numbers with the final scores and Fisher consensus. In this appendix and in Appendix\,\ref{app:latent_scores}, the AUC against the visual labels separates the Technical spectra other than isolated spikes from the rest. With the rank mean, this AUC is 0.769 for the final ensemble, against 0.758 for all Technical spectra, and with Fisher's method it is 0.761, against the 0.751 of Sect.\,\ref{sec:visual}. We also tested a dense autoencoder at an earlier stage and dropped it because its ranking was unstable across trainings. Table\,\ref{tab:model_selection} tracks the three reduction steps from the five candidates to the final two-model ensemble.

\begin{itemize}
    \item Leaving models out: Dropping \texttt{ResNetAE} kept every metric within tolerance while reducing training time from 6.8 to 5.6 GPU hours. Dropping \texttt{ConvVAE} also met every tolerance, and our selection rule preferred that four-model subset because its training agreement was higher by 0.002. No three-model subset passed every tolerance: the best trio (\texttt{DilatedVAE}, \texttt{ConvVAE}, and \texttt{HybridVAE}) was more sensitive but missed the training-agreement tolerance by 0.010.

    \item One spectral architecture: Because the spectral models rank spectra almost identically (Spearman $\rho = 0.94\text{--}0.98$) and two seeds of \texttt{DilatedVAE} correlate as closely as \texttt{DilatedVAE} and \texttt{ConvVAE} ($\rho = 0.984$), a second spectral architecture adds no more than a second training of the same model. Replacing \texttt{ConvVAE} with a second \texttt{DilatedVAE} training matched the three-model ensemble on every metric except noise alarms (+0.001 over tolerance), so we kept \texttt{DilatedVAE} as the sole spectral architecture.

    \item One training and model weights: Weighting a single \texttt{DilatedVAE} training by 2/3 and \texttt{HybridVAE} by 1/3 matched the two-seed \texttt{DilatedVAE} ensemble within tolerance (agreement 0.834 against 0.849, with a binomial standard error of about 0.011) and outperformed equal weights in both stability and confirmed-redshift flag rate (Table\,\ref{tab:model_selection}). A post-hoc scan lowering the \texttt{HybridVAE} weight from 0.5 to 0 raised agreement to 0.842 at 0.25 and reduced confirmed-redshift flags to 4.9\% at 0, at the cost of emission-line and photometric sensitivity; we retained the pre-declared 1/3 weight. Under Fisher's method, these 2/3 and 1/3 weights apply only to the spectrum view, the latent view, and the local residual alarm (Sects.\,\ref{sec:views} and \ref{sec:consensus}).
\end{itemize}

\begin{table}[t]
  \centering
  \footnotesize
  \setlength{\tabcolsep}{1.8pt}
  \caption{Model-selection ablation on the development set (rank-mean consensus, before adopting Fisher's method; Appendix\,\ref{app:model_selection}).}
  \label{tab:model_selection}
  \begin{tabular}{@{}lcccccc@{}}
    \hline\hline
    \noalign{\smallskip}
    Ensemble & AUC\tablefootmark{a} & $s_{\rm sci}$ & $s_{\rm tech}$ & Noise & Agree & Conf.\ $z$ \\
     & & & & (\%) & & (\%) \\
    \hline
    \noalign{\smallskip}
    All 5 candidates & 0.766 & 0.840 & 0.519 & \dots& 0.879 & \dots\\
    4 models ($-$\texttt{ResNetAE}) & 0.767 & 0.833 & 0.513 & \dots& 0.875 & \dots\\
    4 models ($-$\texttt{ConvVAE}) & 0.766 & 0.840 & 0.505 & \dots& 0.877 & \dots\\
    Dil.+Conv+Hyb. & 0.768 & 0.859 & 0.543 & 4.3 & 0.849 & 7.1 \\
    $2\times$Dil.\ + Hyb. & 0.771 & 0.863 & 0.548 & 4.9 & 0.849 & 7.2 \\
    Dil.\ (2/3) + Hyb.\ (1/3) & 0.770 & 0.857 & 0.545 & 4.4 & 0.834 & 7.2 \\
    Dil.\ (1/2) + Hyb.\ (1/2) & \dots& \dots& \dots& \dots& 0.814 & 8.3 \\
    \hline
  \end{tabular}
  \tablefoot{Dil., Conv, and Hyb.\ abbreviate \texttt{DilatedVAE}, \texttt{ConvVAE}, and \texttt{HybridVAE}. ``Agree'' is the top-5\% overlap between trainings; ``Conf.\ $z$'' is the confirmed-redshift share in the top 5\%; dashes denote values not compared at that step. \tablefoottext{a}{Visual-label AUC separating Technical spectra other than isolated spikes from the rest.}}
\end{table}

\begin{figure}[ht]
  \centering
  \includegraphics[width=\columnwidth]{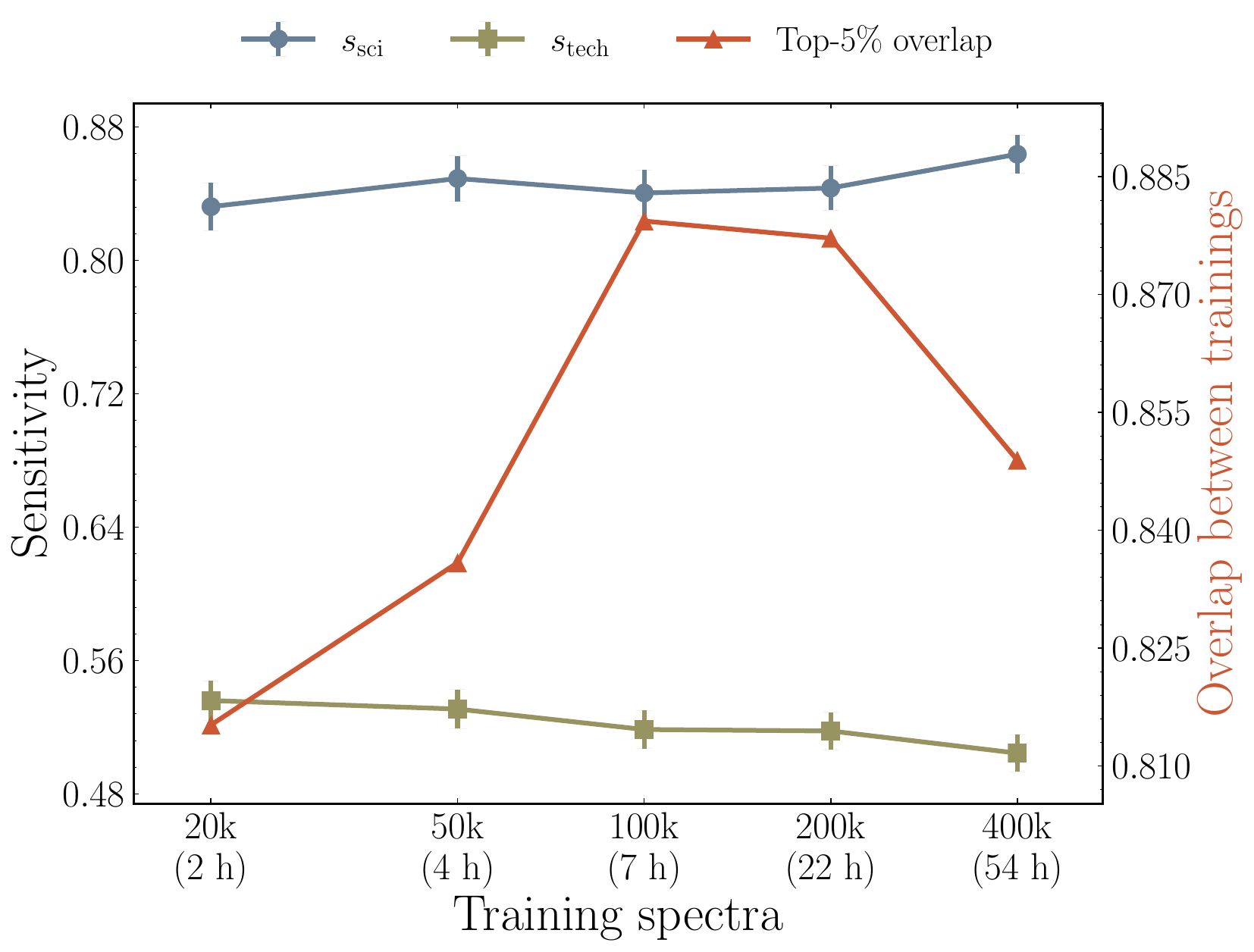}
  \caption{Sensitivity to injected science-like and technical anomalies, $s_{\rm sci}$ and $s_{\rm tech}$, given as the mean of two trainings with its standard error, and top-5\% overlap between the two trainings, against the number of training spectra. The training time is given below each number. The curve was measured with the candidate ensemble (Appendix\,\ref{app:model_selection}).}
  \label{fig:learning_curve}
\end{figure}

The average of networks of the same architecture trained from different initial weights is the original form of neural-network ensembles \citep{hansen1990neural}, and random initialisation is one of the standard ways to make the members of the ensemble differ \citep{dietterich2000ensemble}. Combining helps only for unstable learners \citep{zimek2014ensembles}, and our autoencoders are unstable, with an agreement between two trainings of a single model of 0.77--0.83. Autoencoders of the same structure also give similar scores \citep{chen2017outlier}, as our two trainings do. For the learning curve of Fig.\,\ref{fig:learning_curve}, we used all five candidate models, before reducing the ensemble. Training them took 6.8 GPU hours at \num{100000} spectra, against 22 and 54 hours at \num{200000} and \num{400000}, respectively.

\section{\label{app:latent_scores}Latent-space scores}
We compared eight latent-space scores on the development set (Sect.\,\ref{sec:latent_choice}): Gaussian mixture model negative log-likelihood \citep[GMM;][]{gmm_review}, hierarchical density-based spatial clustering of applications with noise \citep[HDBSCAN;][]{campello2013} outlier score, $k$NN distance, normalising-flow density \citep{2023ApJ...956L...6L}, Isolation Forest, Mahalanobis distance \citep{mahalanobis1936}, posterior--prior KL divergence, and LOF. These fall into three nearly redundant rank-correlation groups, and larger sets improved performance only by increasing the effective weight of the latent view (at equal weight, GMM likelihood alone matched the full set). Weighting the latent view as five scores in the rank-mean consensus, our adopted trio (LOF, Isolation Forest, and $k$NN) matched the five-score set (adding GMM and HDBSCAN) across every metric: visual-label AUC 0.769 against 0.776, $s_{\rm sci}$ 0.870 against 0.871, $s_{\rm tech}$ 0.556 against 0.558, training agreement 0.854 against 0.860, noise alarms 3.9\% for both, and confirmed-redshift flags 6.2\% against 6.8\%. The weight of five is retained in \texttt{score\_dilated} and \texttt{score\_hybrid} (Table\,\ref{tab:catalogue_columns_all}), while under Fisher's method the three latent scores per model contribute six of the nine terms.

\section{\label{app:injections}Injected anomalies}

Table\,\ref{tab:injections} lists the injected anomaly classes and amplitudes across our three test sets (Sect.\,\ref{sec:validation_design}). For the development-set spectral injections, defects are added to the preprocessed flux with amplitudes scaled to each spectrum's standard deviation $s$, except for isolated spikes, which are scaled to the per-spectrum pixel noise $\sigma$ (the robust scatter of the first differences divided by $\sqrt{2}$; Sect.\,\ref{sec:local}). For the raw-flux injections, defects scaled to the raw pixel noise $\sigma$ are added to visually Clean spectra in physical flux (within the trimmed wavelength range on pixels with at least one dither) before running stage 0 and preprocessing. For the photometric injections, only the observed scaled fluxes are perturbed in units of each band's robust standard deviation in the development set, except for photometry swaps, which substitute the photometry of another source.

\begin{table*}
\caption{Injected anomalies and their three strengths.}
\label{tab:injections}
\centering
\begin{tabular}{p{0.15\linewidth}p{0.4\linewidth}p{0.38\linewidth}}
\hline\hline
\noalign{\smallskip}
Class & Development set (preprocessed flux) & Raw flux \\
\hline
\noalign{\smallskip}
Extreme line & Gaussian line, width 2.5\,px, peak 3, 6, 12\,$s$ & \dots\\
Broad line & Gaussian line, width 12, 25, 50\,px, peak 1.5\,$s$ & \dots \\
Isolated spike & one pixel, $\pm 8$, 20, 50\,$\sigma$ & one to three pixels, $+(6\text{--}9)$, $(12\text{--}18)$, $(30\text{--}45)\,\sigma$ \\
Continuum break & step of $\pm 0.5$, 1, $2\,s$ from a random pixel to the end & step of $\pm 1.5$, 3, $7.5\,\sigma$ from a random pixel to the end \\
Oscillation & sinusoid, period 25\,px, amplitude 0.15, 0.3, $0.6\,s$ & sinusoid, period 50--200\,px, amplitude 1.5, 3, $7.5\,\sigma$ \\
Over-subtraction & trough of 250\,px (Hann window), depth 0.5, 1, $2\,s$ & block of 20, 60\,px, or half of the range, lowered by the median flux plus 1.5, 3, $7.5\,\sigma$ \\
Plateau & block of 15, 40, 100\,px set to the flux of its first pixel & block of 10, 30, 80\,px set to its mean $\pm 1.5$, 3, $7.5\,\sigma$ \\
Masked block & block of 30, 80, 200\,px set to zero and flagged \texttt{NOT\_USE} & block of 20, 60, 160\,px set to zero and flagged \texttt{NOT\_USE} \\
Spiky noise & \dots & Student-$t$ noise ($\nu = 3$) of scale 2, 4, $8\,\sigma$ added to 5, 15, 30\% of the pixels \\
\noalign{\smallskip}
\hline
\noalign{\smallskip}
Photometry swap & photometry of another source at the 25th, 50th, 90th percentile of the photometric distance & \dots \\
Colour tilt & linear gradient across the bands, $\pm 0.5$, 1, 2 robust standard deviations at the ends & \dots \\
Band shift & one band shifted by $\pm 1$, 2, 4 robust standard deviations & \dots \\
Level shift (control) & all bands shifted by $+0.5$, 1, 2 robust standard deviations & \dots \\
\hline
\end{tabular}
\tablefoot{The development set has 100 base spectra per set (spectral and photometric), each copied once per class and strength; the raw-flux set has 40 copies per class and strength, drawn from 278 Clean spectra. The recall of Sect.\,\ref{sec:Results} uses the two higher strengths of the development set.}
\end{table*}

\section{\label{app:examples}Individual sources}
\begin{figure*}[!tp]
  \centering
  \includegraphics[width=0.63\linewidth]{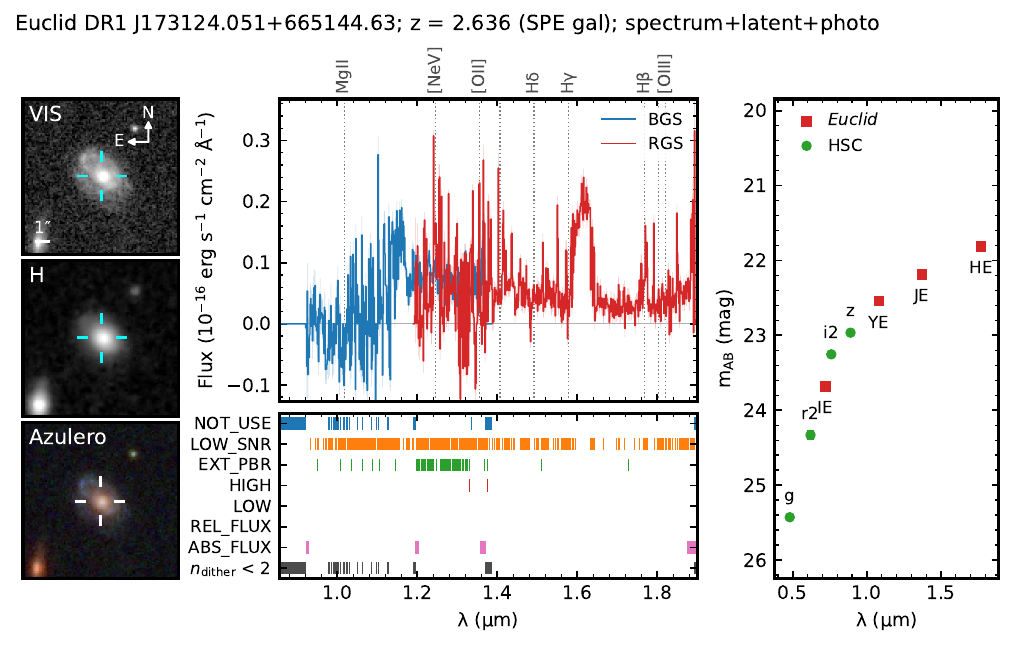}\\[3pt]
  \includegraphics[width=0.63\linewidth]{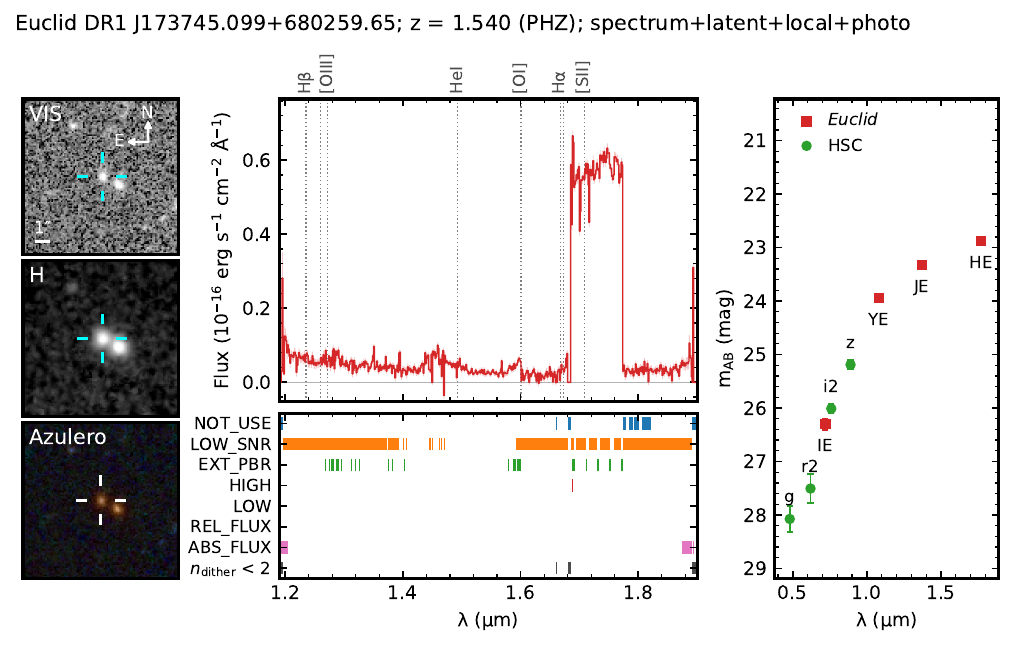}\\[3pt]
  \includegraphics[width=0.63\linewidth]{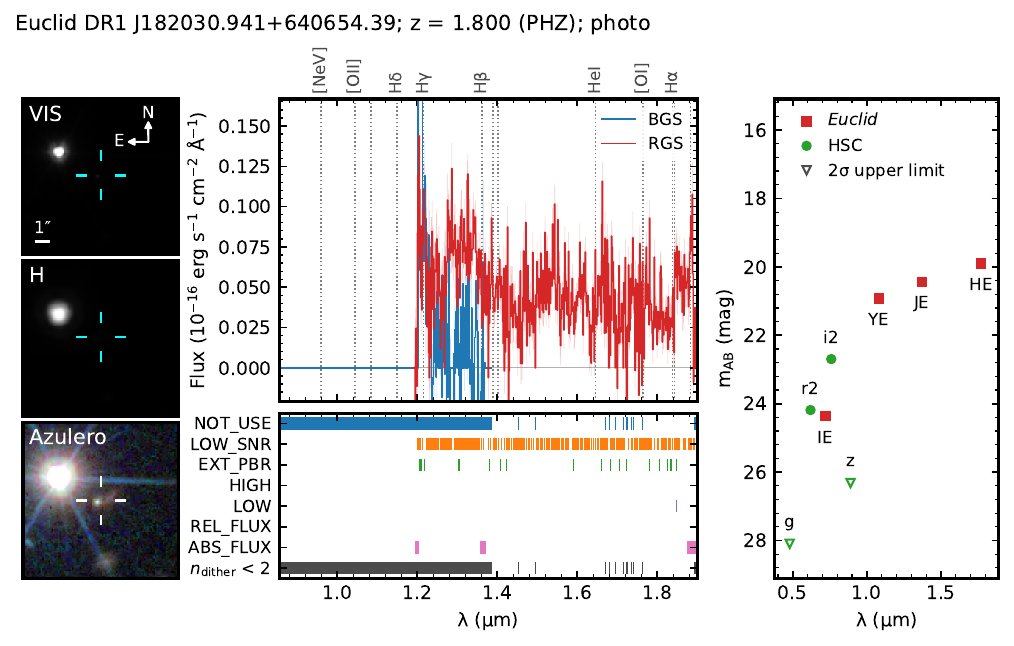}
  \caption{Three technical and neighbour-contamination anomalies. Each row shows, from left to right, the VIS and \HE\ cutouts and a colour composite, the NISP spectra with their bitmasks (red grism, and blue grism when observed, although \texttt{Anomalus} uses the red grism only), and the photometry (AB magnitudes from the MER 1-FWHM aperture fluxes, where open triangles mark $2\sigma$ upper limits). The title gives the redshift used for the line positions, its source, and the alarms. \emph{Top}: Extraction failure flagged by the spectrum, latent, and photometric views. \emph{Middle}: Sharp-edged plateau, possibly from an overlapping neighbour spectrum, flagged by all views and the local residual alarm. \emph{Bottom}: Faint galaxy near a bright star whose NIR photometry is contaminated by the star, ranked first in the photometric view.}
  \label{fig:source_examples}
\end{figure*}

\begin{figure*}[!tp]
  \centering
  \includegraphics[width=0.63\linewidth]{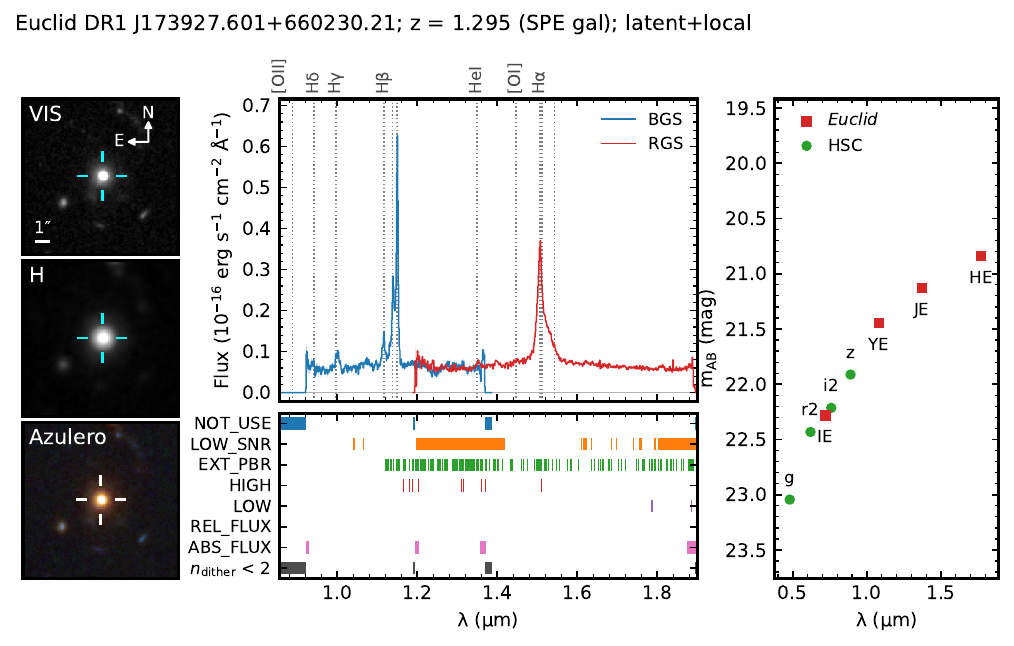}\\[3pt]
  \includegraphics[width=0.63\linewidth]{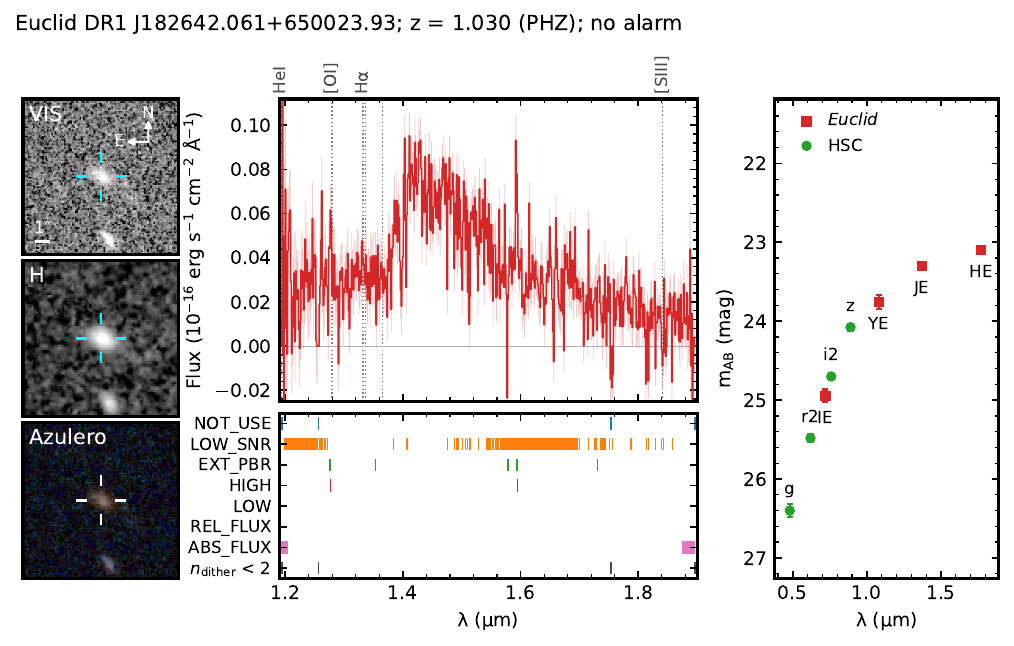}\\[3pt]
  \includegraphics[width=0.63\linewidth]{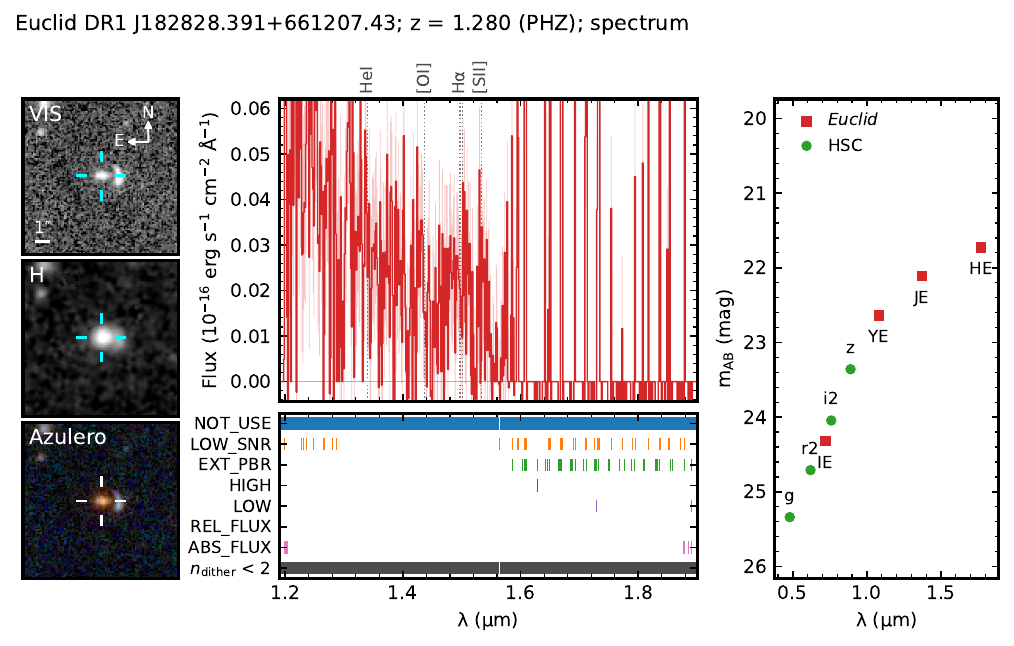}
  \caption{Three astrophysical and multi-view anomalies (panels as in Fig.\,\ref{fig:source_examples}). \emph{Top}: Broad-line AGN with strong H$\alpha$, flagged by the latent view and local residual alarm. \emph{Middle}: WISE mid-infrared AGN with a poorly extracted spectrum, in the top 10\% of the photometric view without an alarm. \emph{Bottom}: Red source with a bluer companion resolved in VIS (lens candidate or merger), flagged by the spectrum view with a photometric percentile just below the alarm; its spectrum is almost entirely flagged \texttt{NOT\_USE}, with a low number of dithers.}
  \label{fig:source_examples2}
\end{figure*}

Figures\,\ref{fig:source_examples} and \ref{fig:source_examples2} show six sources selected among the spectra flagged by the catalogue, independently of the blind classification of Sect.\,\ref{sec:classification}. They illustrate the range of what our ranking finds, not its statistics, given in Sects.\,\ref{sec:composition}--\ref{sec:photo_view}.

\begin{itemize}
    \item Source 1 (Euclid\,DR1\,J173124.051+665144.63; consensus top 0.1\%, all three view alarms) is dominated by a SIR extraction failure, rendering its pipeline redshift ($z = 2.64$) unreliable. It typifies the multi-view technical failures that dominate the top of the consensus (Sect.\,\ref{sec:visual}).

\item Source 2 (Euclid\,DR1\,J173745.099+680259.65; consensus top 0.001\%, all three view alarms and local alarm) shows a flat red-grism continuum interrupted by a sharp-edged plateau between 1.68 and 1.78\,\micron, inconsistent with a single galaxy at its photometric redshift ($z = 1.54$). VIS and \HE\ images resolve a neighbour about \ang{;;1} away whose overlapping spectrum is a possible origin of the plateau.

\item Source 3 (Euclid\,DR1\,J182030.941+640654.39; first in the photometric view, consensus percentile 0.96, photometric alarm only) is a faint galaxy about \ang{;;4} from a bright star. Its \YE, \JE, and \HE\ aperture magnitudes (20.9, 20.4, 19.9) are over three magnitudes brighter than \IE\ (24.4) with non-positive HSC $g$ and $z$ fluxes, suggesting that the NIR apertures include light from the star, whose image is broader in NISP than in VIS \citep{EuclidSkyOverview,DR1-TP005}. Such objects partly drive the excess of \textit{Gaia} stars and bright-star masks in the photometric view (Sect.\,\ref{sec:photo_view}).

\item Source 4 (Euclid\,DR1\,J173927.601+660230.21; consensus top 0.5\%, latent and local alarms, photometric percentile 0.93) is a broad-line AGN at $z = 1.30$ with prominent broad H$\alpha$ emission. The local alarm detects the line while the latent view flags its atypical spectral shape, illustrating the strong AGN enrichment at the top of the ranking (Sect.\,\ref{sec:classification}).

\item Source 5 (Euclid\,DR1\,J182642.061+650023.93; consensus percentile 0.58, no alarm, photometric percentile 0.93) is a mid-infrared AGN matched within \mbox{\ang{;;0.6}} in CatWISE2020 \citep{2021ApJS..253....8M,2010AJ....140.1868W} with W1$-$W2 $= 1.11$ \citep[Vega;][]{2012ApJ...753...30S}. A consensus cut alone would miss it, whereas ranking by the photometric view surfaces the mismatch (Sect.\,\ref{sec:disc_consensus}).

\item Source 6 (Euclid\,DR1\,J182828.391+661207.43; consensus percentile 0.997, spectrum alarm, photometric percentile 0.947) has almost every pixel flagged \texttt{NOT\_USE} with fewer than two dithers. VIS resolves a compact red galaxy with a bluer companion that is blended in NISP apertures, which might explain the higher photometric score. This source is a lens candidate, a close pair, or merger system.
\end{itemize}

\section{\label{app:composition_rankings}Composition of the four rankings}
Table\,\ref{tab:composition_rankings} gives the enrichment of each type of Sect.\,\ref{sec:composition}, and of additional catalogue properties, in the top 1\% of the consensus and of each view. It complements Table\,\ref{tab:composition} by separating the individual views, and shows how sources without a galaxy redshift, QSOs, VIS drop-outs, and stars concentrate differently across rankings.
\begin{table}
  \caption{Share in the top 1\% of the ranking divided by the share in the catalogue, representing the enrichment compared with a random sample. \emph{Top}: Same as Table\,\ref{tab:composition}. \emph{Bottom}: Other properties such as \textit{Gaia} stars, point-like sources (MER point-like probability above 0.5), deblended sources (MER deblending flag), sources at $z > 2.5$, and sources with extreme emission lines (Sect.\,\ref{sec:recipes}). An asterisk marks an enrichment that differs from one after the Benjamini--Hochberg correction ($q < 0.01$). Samples of \num{20000} spectra for the consensus and 5000 for each view.}
  \label{tab:composition_rankings}
  \centering
  \setlength{\tabcolsep}{3pt}
  \begin{tabular}{lrrrr}
    \hline\hline
    \noalign{\smallskip}
    Type / property & Consensus & Spectrum & Latent & Photometric \\
    \hline
    \noalign{\smallskip}
    Star & 0.88$^*$ & 0.79$^*$ & 0.50$^*$ & 1.39$^*$ \\
    Bright-star mask & 0.90$^*$ & 1.09 & 0.92 & 1.47$^*$ \\
    VIS drop-out & 2.99$^*$ & 3.56$^*$ & 2.56$^*$ & 1.14 \\
    QSO & 7.40$^*$ & 0.38 & 6.26$^*$ & 3.61$^*$ \\
    Galaxy, reliable $z$ & 0.52$^*$ & 0.49$^*$ & 0.69$^*$ & 0.75$^*$ \\
    Galaxy, other $z$ & 0.73$^*$ & 0.73$^*$ & 0.86$^*$ & 0.73$^*$ \\
    No galaxy $z$ & 4.20$^*$ & 4.31$^*$ & 3.87$^*$ & 1.77$^*$ \\
    \noalign{\smallskip}
    \hline
    \noalign{\smallskip}
    \textit{Gaia} star & 1.50$^*$ & 1.50$^*$ & 0.42$^*$ & 2.04$^*$ \\
    Point-like & 0.64$^*$ & 0.38$^*$ & 0.49$^*$ & 1.17$^*$ \\
    Deblended & 0.93$^*$ & 0.96 & 0.79$^*$ & 1.27$^*$ \\
    $z > 2.5$ & 1.20$^*$ & 1.24$^*$ & 1.35$^*$ & 0.58$^*$ \\
    Extreme lines & 1.36$^*$ & 1.69$^*$ & 1.41 & 1.39 \\
    \hline
  \end{tabular}
\end{table}

\end{appendix}
\label{LastPage}
\end{document}